\documentclass[twocolumn]{aastex701}
\usepackage{amsmath,amstext}
\usepackage[T1]{fontenc}
\usepackage{txfonts} 
\usepackage[figure,figure*]{hypcap} 
\usepackage{booktabs}
\usepackage{comment}
\usepackage{xcolor}

\newcommand*{\kms}{\,km~s$^{-1}$}

\newcommand{\revision}[1]{\textcolor{black}{#1}}

\shorttitle{Perspective Rotation}
\shortauthors{Hicks \& Geha}
\begin{document}

\title{Perspective Rotation in the Milky Way Satellite Galaxy Population}

\author[0009-0004-5525-9500]{Andy~Hicks}
\affiliation{Department of Astronomy, Yale University, New Haven, CT 06520, USA}
\email[show]{andrew.hicks@yale.edu}

\author[0000-0002-7007-9725]{Marla~Geha}
\affiliation{Department of Astronomy, Yale University, New Haven, CT 06520, USA}
\email{marla.geha@yale.edu}

\begin{abstract}

We present a systematic treatment of perspective rotation in the Milky Way satellite population.   Perspective rotation is the introduction of an apparent radial velocity gradient across a given stellar system, arising solely from an object's proper motion and angular extent.  We describe and assess the magnitude of this effect for all known Milky Way satellite galaxies and globular clusters.  We identify 22 satellite galaxies with greater than 0.5\kms\ perspective rotation gradients at the half-light radius; no globular clusters have perspective gradients greater than 0.45\kms. Based on both mock and measured radial velocities from the Keck DEIMOS stellar archive, we find that correcting for perspective rotation typically affects the inferred velocity dispersions by less than 3\%, but can be as large as 20\% in the case of the extended satellite Bo\"otes\,III. \revision{Correcting for this effect significantly weakens evidence for a radial velocity gradient in Fornax dSph, while strengthening a gradient in Ursa Major II. To account for non-uniform radial coverage and ensure robust gradient detection, we recommend applying perspective corrections directly to individual stellar velocities prior to kinematic modeling, rather than subtracting a perspective rotation vector from a fitted gradient.}  We provide analytic expressions to apply perspective rotation corrections to individual stars.  Given the improved velocity precision expected in upcoming radial velocity surveys, we recommend correcting for this subtle, but systematic, effect in all radial velocity measurements of individual stars for satellites within 250 kpc.
  
\end{abstract}
\section{Introduction}

The proximity of the Milky Way's stellar satellites allows for detailed study of their  kinematics.   Radial velocity measurements of individual stars remain the primary way to estimate internal dynamical properties in Milky Way satellite galaxies and globular clusters \citep[e.g.,][]{walker2009, battaglia2013, baumgardt2019, simon2019, GEHA2026A}.   While bulk proper motions are available for most Milky Way satellites \citep{gaia2026, fritz2018, pace2022}, proper motion measurements for individual stars remain insufficiently precise to constrain internal kinematics, except in a few systems \citep[e.g.,][]{massari2020,vitral2024,vitral2026}.   

The proximity of the Milky Way's stellar satellites also makes them prone to geometric effects.   One such effect is {\it perspective rotation}.   First introduced by \citet{feast_analysis_1961},  perspective rotation is the apparent introduction of a radial  (line-of-sight)  velocity gradient across a given stellar system in the plane of the sky \citep{vandeven2006,pace2020}.   The significance of perspective rotation is larger for systems which are more nearby, have larger proper motion and/or are more extended on the sky.   This effect can mimic a true internal gradient in radial velocity samples, even when none is present.

Studies combining radial velocity and proper motion measurements for individual stars naturally correct for perspective rotation \citep[e.g.,][]{baumgardt2019, bianchini2018}. For example, \citet{vandeven2006} corrected the observed velocity field of the globular cluster $\omega$ Centauri for the perspective rotation induced by the cluster's space motion before fitting axisymmetric dynamical models to the residual signal. \citet{wan2021} demonstrated that the majority of the observed radial velocity gradient in NGC 3201 is due to its large proper motion (8.6\,mas yr$^{-1}$); subtracting the perspective contribution reduces the internal gradient signal by nearly a factor of ten. \revision{Similarly, in the Milky Way's classical dwarf spheroidal (dSph) galaxies many studies have accounted for perspective rotation \citep[e.g.,][]{walker2011, wheelerNospinZoneRotation2017a, pace2020, Sander2020, ji_kinematics_2021, arroyopolonio2025, yang2025, pascale2026, vitral2026}. Furthermore, recent works combining \textit{Gaia} proper motions with line-of-sight velocities have investigated the three-dimensional internal kinematics of classical dSphs, explicitly accounting for perspective rotation to isolate intrinsic velocity gradients and explore their physical origins \citep[e.g.,][]{delpino2021, martinez-garcia2023}.}

For \revision{larger or disrupting} Milky Way \revision{satellite} galaxies, the LMC serves as a primary case study for the impact of geometric effects on galactic kinematics. As the Milky Way’s most massive satellite, its proximity and large angular extent make it uniquely susceptible to perspective distortions. As demonstrated by \citet{vandermarel2013}, both line-of-sight and proper motion velocities must be corrected for perspective effects to recover an accurate model of the system's internal dynamics. Similarly for the disrupting Sagittarius \revision{dSph}, \citet{frinchaboy2MASSALLSKYVIEW2012} identified a prominent radial velocity gradient along the remnant's minor axis. However, they demonstrated that once the system’s orbital motion is modeled, this gradient is entirely consistent with perspective rotation, rather than intrinsic rotation.

Perspective rotation has also been exploited, rather than corrected for, as a tool for constraining systemic proper motions of Milky Way dSph from line-of-sight velocities alone. \citet{kaplinghat2008} showed that the perspective-rotation-induced velocity gradients can be inverted to recover a dSph's proper motion with precision competitive with contemporary astrometry, assuming intrinsic rotation is small. \citet{walker2008} applied this approach to observed radial velocity samples in Carina, Fornax, Sculptor, and Sextans, recovering proper motions in good agreement with astrometric measurements for most targets.

\revision{Despite its widespread adoption in globular clusters and luminous classical dSphs, perspective rotation is rarely accounted for in the Milky Way's fainter satellite population, where smaller sample sizes and angular extents have historically led studies to neglect geometric corrections.} The first perspective rotation correction in an ultra-faint \revision{dwarf (UFD)} galaxy was \revision{only recently} presented by \citet{sandford2025} for the Bo\"otes\,I system. These authors subtracted a perspective gradient from the fitted velocity gradient in order to recover the intrinsic gradient.  They detect a $4\sigma$ line-of-sight velocity gradient aligned with Bo\"otes\,I's orbit after correction and \revision{discuss} its potential tidal origin.

Current and upcoming radial velocity surveys, including DESI \citep{Cooper2023}, PFS \citep{kirby2026}, 4MOST \citep{4most_2019}, and the Via Project \citep{via2026}, will substantially expand the sample of radial velocity measurements in Milky Way stellar satellites.  As star counts grow and measurements reach new radial velocity precision, revisiting the treatment of perspective rotation is essential.

\begin{figure}[t!]
\centering
\includegraphics[width=\linewidth]{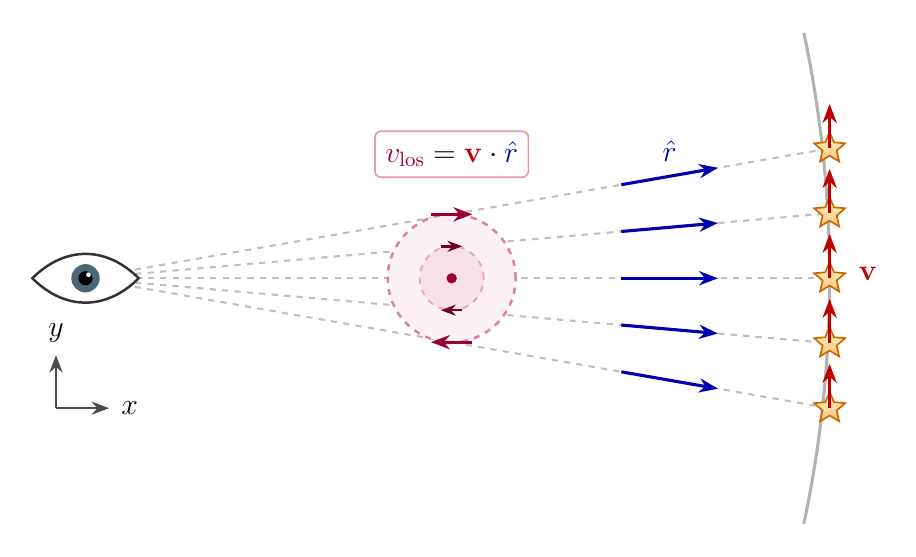}
\caption{Perspective rotation is the introduction of an apparent radial velocity gradient, arising solely from an object's proper motion and angular extent.    Illustrated in this schematic,  the position vector ($\hat{r}$) is not perfectly perpendicular to the proper motion component of the velocity ($\hat{r}\not= \hat{x}$), except at a system's center.  The line-of-sight velocity is defined by $v_{\rm los} = \boldsymbol{v} \cdot \hat{r}$.   Thus, an apparent linear-gradient can be induced in radial velocity samples.}
\label{fig:schematic}
\end{figure}

In this paper we present a systematic study of perspective rotation in the Milky Way satellite population.   In \S\,\ref{sec_theory}
we explain this effect and assess the magnitude of perspective rotation for all known Milky Way satellite galaxies and globular clusters. In \S\,\ref{sec: analytical_pred} we make analytical predictions for the impact of the perspective correction. 
In \S\,\ref{sec_data} we develop a method to assess the presence and statistical significance of a radial velocity gradient.   In \S\,\ref{sec:results} we apply this method to mock data and the Keck/DEIMOS stellar archive and assess cases where perspective corrections meaningfully change inferred radial gradients and velocity dispersions.  In \S\,\ref{sec:future} we provide our outlook for the future and describe an online tool, \texttt{persprot}\footnote{ \url{https://github.com/ahicks778/persprot}}, to easily compute perspective rotation corrections.   In \S\,\ref{sec:conclusion} we provide a brief summary of our work.  

\section{Perspective Rotation \& Corrections}
\label{sec_theory}

We first describe and define perspective rotation (\S\,\ref{sec_ps}), providing simple expressions to assess the magnitude of perspective rotation and correct individual star radial velocity measurements for this effect.   We then assess the magnitude of perspective rotation within the half-light radius for all known Milky Way satellite galaxies and globular clusters (\S\,\ref{sec_mass}).

\subsection{What is Perspective Rotation?}\label{sec_ps}

Perspective rotation is the apparent introduction of a linear radial velocity gradient across a given stellar system in the plane of the sky \citep{feast_analysis_1961,vandeven2006,pace2020}.  This apparent gradient is a geometric consequence of the curvature of the celestial sphere, whereby line-of-sight vectors increasingly deviate from the normal to the tangent plane defined at the system's center as angular separation increases.

Figure \ref{fig:schematic} provides a schematic to visualize perspective rotation. Here we consider a collection of stars belonging to a stellar system with some collective proper (transverse) motion in the y-axis direction only, $\boldsymbol{v}=\revision{0\hat{x}+v_{t}\hat{y}}$. Due to the extended size of this system, the line of sight vectors to the observer are not perfectly perpendicular, that is $\hat{r}\not= \hat{x}$ except at the system's center.  This results in a non-negligible contribution to the observed line of sight velocity, $v_{\rm los}=\boldsymbol{v}\cdot\hat{r}$, for any star offset from center.  Because most radial velocity studies implicitly assume a model in which the line of sight vectors are parallel to each other, and normal to the tangent plane,  this manifests as a linear radial velocity gradient along the proper motion axis as shown in the foreground image. This gives the appearance that the system is rotating, even when it is entirely dispersion-supported.

Consider an observer at rest at the origin of an equatorial coordinate system. For a system with bulk 3D space velocity $\boldsymbol{v} = (v_x, v_y, v_z)$, any source located at sky position $(\alpha, \delta)$ that is at rest relative to the system's center shares this same velocity $\boldsymbol{v}$. Its observed line-of-sight velocity is given by projecting the bulk velocity onto the object's local radial unit vector $\hat{\boldsymbol{r}}(\alpha, \delta)$, yielding
\begin{equation}
\label{eq:los}
v_{\rm los}(\alpha,\delta) =  \boldsymbol{v} \cdot \hat{\boldsymbol{r}} = v_x \cos{\alpha}\cos{\delta}+v_y \sin{\alpha}\cos{\delta} +v_z\sin{\delta}.
\end{equation}
Taylor expanding $v_{\rm los}(\alpha,\delta)$ to first order around the system center $(\alpha_0,\delta_0)$ yields\footnote{An exact expression can alternatively be obtained by evaluating the full 3D vector difference $\boldsymbol{v} \cdot \left[\hat{\boldsymbol{r}}(\alpha,\delta) - \hat{\boldsymbol{r}}(\alpha_0,\delta_0)\right]$, which most notably includes an additional symmetric second-order term, $-\frac{1}{2} v_{\rm los}(\alpha_0,\delta_0)(\Delta\alpha_*^2 + \Delta\delta^2)$.}

\begin{equation}
    \label{eq:TaylorExp}
    v_{\rm los}(\alpha,\delta) \approx v_{\rm los}(\alpha_0,\delta_0) + \Delta\alpha\left. \frac{\partial v_{\rm los}}{\partial\alpha} \right|_{(\alpha_0,\delta_0)} + \Delta\delta\left. \frac{\partial v_{\rm los}}{\partial\delta} \right|_{(\alpha_0,\delta_0)},
\end{equation}
where $\Delta\alpha = (\alpha-\alpha_0)$ and $\Delta\delta = (\delta-\delta_0)$. Evaluating the partial derivatives of Eq. \eqref{eq:los} at $(\alpha_0, \delta_0)$ and collecting terms gives

\begin{equation}
\label{eq:endofproof}
v_{\mathrm{los}}(\alpha,\delta) \approx
v_{\rm los}(\alpha_0,\delta_0)
+ \Delta_p
\end{equation}
with
\begin{equation}
\label{eq:pcorr}
\begin{split}
    \Delta_p = 4.7405 \left(\frac{\pi \; \rm{rad}}{180 \;\rm{deg}}\right)\left(\frac{D}{\mathrm{kpc}}\right)
\Bigg[
\left(\frac{\mu_{\alpha *}}{\mathrm{mas}\,\mathrm{yr}^{-1}}\right)
\left(\frac{\Delta\alpha_*}{\mathrm{deg}}\right) \\ 
+\left(\frac{\mu_{\delta}}{\mathrm{mas}\,\mathrm{yr}^{-1}}\right)
\left(\frac{\Delta\delta}{\mathrm{deg}}\right)
\Bigg] \; \mathrm{km \; s^{-1}}.
\end{split}
\end{equation}
In the above equation we have substituted in the true-angle separation $\Delta \alpha_* \equiv \Delta \alpha \cos\delta_0$ as well as the proper motions in the tangent plane
\begin{equation}
    \mu_{\alpha*} \equiv \mu_\alpha \cos\delta_0 = \frac{-v_x\sin\alpha_0 + v_y\cos\alpha_0}{D},
\end{equation}
\begin{equation}
\mu_\delta = \frac{-v_x\cos\alpha_0\sin\delta_0 - v_y\sin\alpha_0\sin\delta_0 + v_z\cos\delta_0}{D}.
\end{equation}

We see that this bulk proper motion of the system across the plane of the sky introduces a bias, $\Delta_p$,  which must be corrected for before fitting for an intrinsic gradient. Given a star at $(\alpha,\delta)$ embedded in a system with center $(\alpha_0,\delta_0)$ and bulk proper motion $(\mu_{\alpha},\mu_{\delta})$, the perspective-corrected (PC) radial velocity, $v_{PC}$, is given by

\begin{equation}\label{eq:Pcorr}
    v_{{\rm PC}}(\alpha,\delta) = v_{{\rm los,measured}} - \Delta_p(\alpha,\delta).
\end{equation}

\begin{figure*}[t!]
\centering
\includegraphics[width=\textwidth]{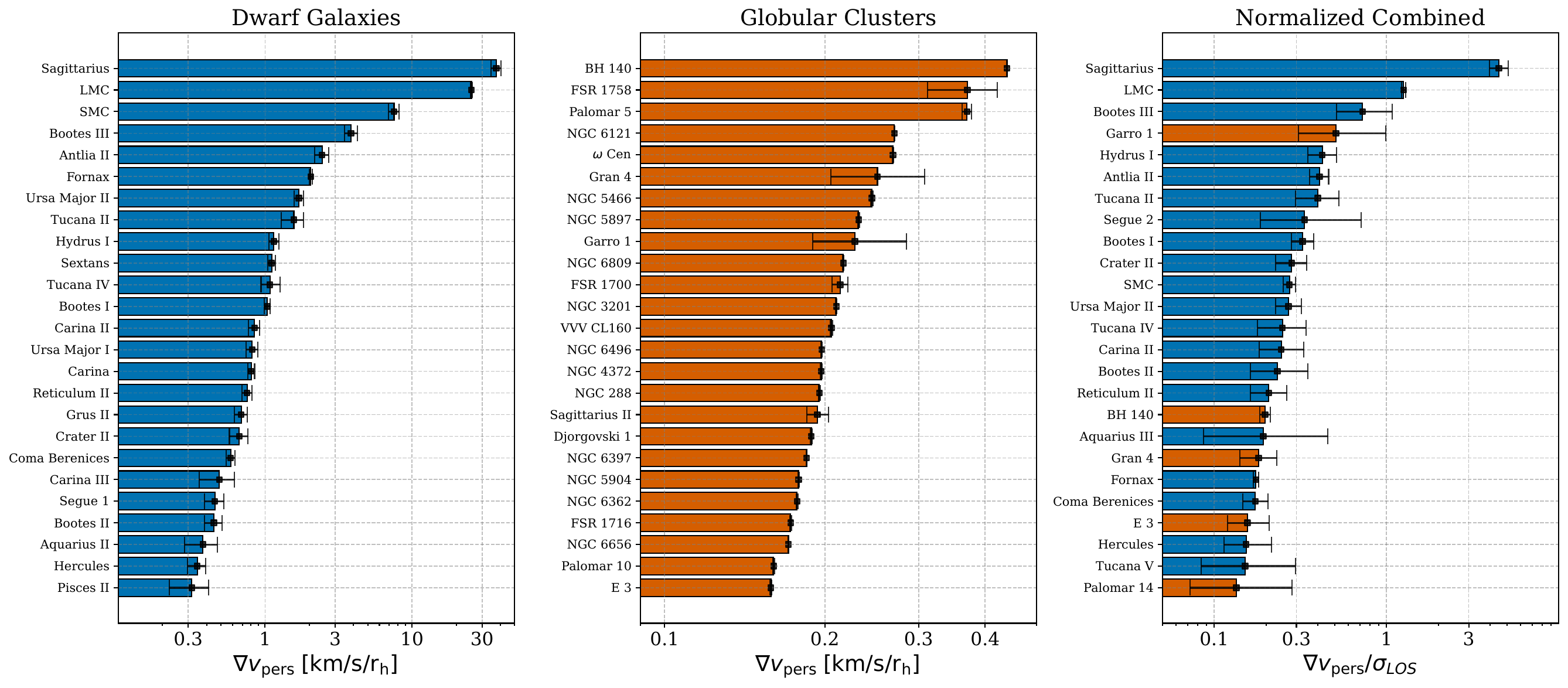}
\caption{Rank-order comparison of the perspective rotation, $\nabla v_{\rm pers}$, within the half-light radius for the top 25 Milky Way satellite galaxies (left) and globular clusters (middle). Gradients are computed using Eq.~\eqref{eq: vpers}, adopting physical properties from \cite{LVDB2025}. The right panel shows the combined sample ranked by the perspective gradient normalized by the line-of-sight velocity dispersion, $\sigma_{\rm los}$, highlighting systems for which perspective rotation is expected to be most dynamically important.}
\label{fig:rank_order_vpers}
\end{figure*}

This formulation is equivalent to the correction presented by \citet[][Eq.~6]{vandeven2006}, differing only in the unit-conversion prefactor. \revision{Eq.~\eqref{eq:pcorr} can also be recovered as the small-angle approximation to the tangential-velocity contribution in the exact spherical-geometry formulation of \citet[][Eq.~6]{delpino2021}. Similarly, \citet[][Appendix]{walker2008} derives a general 3D vector projection of the systemic motion onto individual stellar lines of sight—analogous to our Eq.~\eqref{eq:los}. Below we explicitly compute the difference between the exact expression and our first-order expansion in Eq.~\eqref{eq:pcorr}, finding it to be generally negligible across the angular scales considered here.}

Propagating the observational uncertainties in the bulk distance and systemic proper motion, the variance of this perspective correction is

\begin{equation}
\label{eq: pcorr_err}
\begin{split}
\sigma^2_{\Delta_p} &= 6.845\cdot 10^{-3} \Bigg[ 
 \left(\frac{\sigma_D}{\mathrm{kpc}}\right)^2 \left( \frac{\mu_{\alpha *}}{\mathrm{mas}\,\mathrm{yr}^{-1}} \frac{\Delta\alpha_*}{\mathrm{deg}} + \frac{\mu_{\delta}}{\mathrm{mas}\,\mathrm{yr}^{-1}} \frac{\Delta\delta}{\mathrm{deg}} \right)^2 \\
&\quad + \left(\frac{D}{\mathrm{kpc}}\right)^2 \Bigg( \left(\frac{\Delta\alpha_*}{\mathrm{deg}} \frac{\sigma_{\mu_{\alpha *}}}{\mathrm{mas}\,\mathrm{yr}^{-1}}\right)^2 + \left(\frac{\Delta\delta}{\mathrm{deg}} \frac{\sigma_{\mu_{\delta}}}{\mathrm{mas}\,\mathrm{yr}^{-1}}\right)^2 \\
&\quad \revision{+ 2 \rho_{\mu_{\alpha *},\mu_\delta} \frac{\Delta\alpha_*}{\mathrm{deg}} \frac{\Delta\delta}{\mathrm{deg}} \frac{\sigma_{\mu_{\alpha *}}}{\mathrm{mas}\,\mathrm{yr}^{-1}} \frac{\sigma_{\mu_{\delta}}}{\mathrm{mas}\,\mathrm{yr}^{-1}} \Bigg)
\Bigg] \; \mathrm{km^2 \; s^{-2}},}
\end{split}
\end{equation}
\revision{where $\rho_{\mu_{\alpha *},\mu_\delta}$ is the correlation coefficient between the systemic proper motion components $\mu_{\alpha *}$ and $\mu_{\delta}$.}
For a given star in a stellar system, Eqs.~\eqref{eq:pcorr}, \eqref{eq:Pcorr} and \eqref{eq: pcorr_err} can be used to correct the measured radial velocity for perspective rotation.   \revision{While adding $\sigma_{\Delta_p}$ in quadrature neglects the spatial covariance induced by shared systemic distance and proper motion uncertainties, this approximation remains negligible at current measurement precisions.
We provide an online tool  \texttt{persprot} to easily apply these corrections, including an option to compute the full covariance matrix, as described in \S\,\ref{ssec:persprot}.}

To assess the magnitude of the perspective rotation correction and illustrate how it generates a linear velocity gradient along the proper motion axis, we adopt a sky-plane polar coordinate system centered at $(\alpha_0,\delta_0)$. Thus we consider a coordinate system for which $\boldsymbol{s}=\begin{pmatrix}
\Delta \alpha_*\\ \Delta \delta
\end{pmatrix} = R\begin{pmatrix}
\cos{\phi}\\ \sin{\phi}
\end{pmatrix}$ where $R$ is the projected distance from the center in radians and $\phi$ is the angle measured counterclockwise from the $\Delta \alpha$ axis. Similarly 
$\boldsymbol{v_t}=D\begin{pmatrix}
\mu_{\alpha *}\\ \mu_\delta
\end{pmatrix} = v_t\begin{pmatrix}
\cos{\phi_t}\\ \sin{\phi_t}
\end{pmatrix}$ where $D$ is the distance to the system and $v_t$ is the system's tangential velocity in $\mathrm{km \; s^{-1}}$ along a fixed angle $\phi_t$ allowing us to write the correction

\begin{equation}
    \label{eq:dipole}
   \Delta_p =  \boldsymbol{v_t}\cdot\boldsymbol{s} = R \ v_t\cos{(\phi-\phi_t)} \;  \mathrm{km \;s^{-1}} .
\end{equation}
This expression illustrates that perspective rotation introduces a {\it linear} gradient along the axis of proper motion that scales with the angular size of an object, $R$, and the system's bulk tangential velocity $v_t$.

In \S\,\ref{sec_mass}, we will take Eq.~(\ref{eq:dipole}) with $\phi=\phi_t$ to be the perspective gradient $\nabla v_{\rm pers}$ in units of half-light radius $R = r_h$ such that along the proper motion axis its magnitude is 
\begin{equation} 
\label{eq: vpers}
    \nabla v_{\rm pers} = 4.7405 \left(\frac{r_h}{\mathrm{rad}}\right)
    \left(\frac{D}{\mathrm{kpc}}\right)
    \left(\frac{\mu_t}{\mathrm{mas \; yr^{-1}}}\right) \; \mathrm{km \; s^{-1}}\;r_h^{-1}.
\end{equation}
We next apply this equation to Milky Way satellites and assess the magnitude of the perspective rotation correction within the half-light radius.

\subsection{Perspective Rotation in Milky Way Satellites}
\label{sec_mass}

We determine the magnitude of perspective rotation ($\nabla v_{\rm pers}$) in Milky Way satellite galaxies and globular clusters in units of half-light radius ($r_h$).    While perspective rotation is present in all radial velocity samples of Milky Way stellar satellites, its relative importance depends on both properties of the system and measurement uncertainties.   

We consider all Milky Way stellar satellites listed in v1.0.1 of the \revision{Local Volume Database} \citep{LVDB2025}, including 54 satellite galaxies and 191 globular clusters.   We adopt system properties from this catalog, including the proper motion ({\tt pmra, pmdec}), heliocentric distance ({\tt distance}), line-of-sight velocity ({\tt vlos\_systemic}), half-light radius ({\tt rhalf}), and associated errors.   The half-light radius here corresponds to the projected 2D semi-major axis half-light radius.

Using Eq.~\eqref{eq: vpers}, we rank-order Milky Way stellar satellites based on the magnitude of perspective rotation, $\nabla v_{\rm pers}$.   In the left panel of Figure~\ref{fig:rank_order_vpers}, we show the rank-ordered top 25 satellite galaxies. There are 22 Milky Way satellite galaxies with perspective rotations greater than 0.5\kms, of which 12 satellite galaxies have greater than 1.0\kms.   This includes the LMC and Sgr dSph, for which perspective rotation has been well-accounted for in the literature \citep[e.g.,][]{vandermarelMagellanicCloudStructure2001a, frinchaboy2MASSALLSKYVIEW2012}, as well as Ursa Major\,II \citep{GEHA2026B} and Tucana\,II \citep{simon2020} for which this effect has not been previously considered. 

\revision{As noted earlier, the exact spherical solution departs slightly from our linear first-order approximation. While the antisymmetric contribution from tangential velocity is negligible (at most $0.06$ \kms\ for Sagittarius), the systemic line-of-sight velocity introduces a symmetric deviation of $v_{\mathrm{los}}\left(1 - \cos\sqrt{\Delta\alpha_*^2 + \Delta\delta^2}\right)$. The total offset is negligible for most systems, but reaches nearly $5.5\%$ ($0.13$ \kms) for Antlia II, $2\%$ ($0.75$ \kms) for Sagittarius, and $1.7\%$ ($0.43$ \kms) for the LMC.} 

In the middle panel of Figure~\ref{fig:rank_order_vpers}, we rank-order the top 25 globular clusters by their perspective gradient.  Globular clusters are more compact as compared to satellite galaxies, and thus on average have smaller perspective gradients by comparison.  None of the globular clusters have perspective rotation gradients larger than 0.5 \kms\ within the half-light radius. The availability of proper motion measurements for individual stars in many globular clusters, means that perspective rotation effects are often accounted for in studying the kinematics of these objects \citep[e.g.,] []{vandeven2006,sollima2019}. 

To further assess the importance of perspective rotation corrections, we consider it relative to the internal velocity dispersion of each system.  
In the rightmost panel of Figure~\ref{fig:rank_order_vpers}, we combine Milky Way satellite galaxies and globular clusters, showing the perspective rotation correction normalized by the observed internal velocity dispersion.  These dispersions are taken from the \citet{LVDB2025} catalog when available, and otherwise supplemented from \citet{GEHA2026B} (for dwarf galaxies) and \citet{Hilker2019} (for globular clusters, using the value at the radius nearest the half-light radius). Objects with no velocity dispersion or only a published upper limit are omitted. There are 3 Milky Way satellites and 1 globular cluster with a normalized perspective gradient over 50-percent. There are a total of 24 satellites and 9 globular clusters where the normalized perspective gradient is more than 10-percent.   We demonstrate the importance of applying this correction in \S\,\ref{sec: vdisp_impact}.   As velocity precision for individual stars improves, this correction will have an impact even for systems with normalized perspective gradients below 10-percent.

\section{Analytical Impact of PC}
\label{sec: analytical_pred}

 In this section we make analytical predictions for how the perspective correction will modify the observed kinematics.

\subsection{Analytical Impact on Gradient Magnitude}
\label{ssec: grad_mag_impact}

We begin by evaluating how perspective rotation directly alters the overall magnitude of the recovered linear velocity gradient in systems with an intrinsic linear gradient.  If we take the measured linear gradient to be the vector sum of the intrinsic gradient and the perspective gradient 
($\boldsymbol{\nabla v_{\rm meas}} = \boldsymbol{\nabla v_{\rm int}} + \boldsymbol{\nabla v_{\rm pers}}$) then the magnitude $ \nabla v_{\rm meas} $ of the resulting measured gradient is given by the law of cosines

\begin{equation}
\label{eq: strength}
 \nabla v_{\rm meas}  = \sqrt{ \nabla v_{\rm int}^2 + \nabla v_{\rm pers}^2 + 2  \nabla v_{\rm int}  \nabla v_{\rm pers} \cos{\theta}},
\end{equation}
where $\theta$ is the angle between the two gradient vectors.  The measured gradient magnitude is maximized when the vectors are parallel and minimized when they are anti-parallel, bounded by the triangle inequality

\begin{equation}
\label{eq: v_bounds}
 | \nabla v_{\rm{int}} - \nabla v_{\rm{pers}} | \leq  \nabla v_{\rm{meas}}  \leq \nabla v_{\rm{int}} + \nabla v_{\rm{pers}}.
\end{equation}
Assuming a uniform angular distribution, the root-mean-square expectation of the measured gradient simplifies to

\begin{equation}
\label{eq: avg_v}
\langle  \nabla v_{\rm meas}  \rangle_{\rm{rms}} = \sqrt{ \nabla v_{\rm int} ^2 +  \nabla v_{\rm pers} ^2}.
\end{equation}
Since the perspective gradient adds in quadrature on average, perspective rotation systematically biases the magnitude of the recovered spatial gradient. While this can act to increase the measured gradient,  the gradient can be smaller than the intrinsic gradient under the specific geometric condition

\begin{equation}
\label{eq: accuracy_condition}
\cos{\theta} \leq -\frac{1}{2}\left( \frac{ \nabla v_{\rm pers} }{ \nabla v_{\rm int} } \right).
\end{equation}
Eq.~\eqref{eq: accuracy_condition} requires significant anti-alignment for the measured gradient magnitude to fall below its intrinsic value. The probability of such cancellation is capped at 50\% and drops as the perspective gradient grows. Once $ \nabla v_{\rm pers}  > 2 \nabla v_{\rm int} $ destructive cancellation is impossible and the measured gradient magnitude always exceeds the intrinsic value.   We evaluate gradients in both mock and observed datasets in \S\,\ref{ssec: mocks} and \S\,\ref{ssec: vrgrad_impact_N}, respectively.

\subsection{Analytical Impact on Velocity Dispersion}
\label{sec: vdisp_impact}

In the faint Milky Way satellites, radial velocity samples are often sparse, with only a few tens of stars measured. In these systems, most work determines a single velocity dispersion which implicitly assumes zero spatial velocity gradient. This is combined with an estimate of a system's size to determine a dynamical mass \citep[e.g.,][]{wolf2010}.
Unmodeled spatial gradients directly inflate the inferred velocity dispersion. We first evaluate this inflation under the assumption that no intrinsic velocity gradient is present (\S\,\ref{sec: ng_vdisp_impact}), and then consider the combined effect when an intrinsic linear velocity gradient is also present (\S\,\ref{sec: full_vidsp_impact}).

\subsubsection{Perspective Rotation Only}
\label{sec: ng_vdisp_impact}
We model the individual line-of-sight velocity measurements, $v_{{\rm meas},i}$, for a sample of $N$ stars, where each measured velocity is drawn according to the distribution

\begin{equation}
\label{eq: pgrad_model}
v_{{\rm meas},i} = v_0 + \sigma_{\rm int} + v_{{\rm err},i} + \boldsymbol{\nabla v} \cdot \boldsymbol{x},
\end{equation}

\noindent
where $v_0$ is the systemic velocity, $\sigma_{\rm int}$ represents the velocity component drawn from the system's internal velocity dispersion, $v_{{\rm err},i}$ is the observational error on each point, and $ \boldsymbol{\nabla v} \cdot \boldsymbol{x}$ is the gradient-induced velocity shift. Here $\boldsymbol{x}$ is the true-angle separation away from the system's center.

Under the assumption that the intrinsic dispersion, measurement errors, and spatial coordinates are mutually uncorrelated, subtracting the empirical observational error contribution (see Appendix~\ref{sec:app_vdisp}) yields the measured dispersion $\sigma_{\rm meas} = \sqrt{\sigma_{\rm int}^2 + L^2 \nabla v_{\rm pers}^2}$. Here we have taken $L^2 = \langle x_{\vert{}\vert{}}^2 \rangle$ to be the average squared distance from the kinematic center projected along the gradient axis and assumed only perspective rotation such that $\nabla v = \nabla v_{\rm{pers}}$. Therefore, if we do not properly account for perspective rotation, we expect to overestimate the measured radial velocity dispersion by

\begin{equation}
\label{eq: disp_factor}
\frac{\sigma_{\rm meas}}{\sigma_{\rm int}} = \sqrt{1 + L^2 \left( \frac{\nabla v_{\rm pers}}{\sigma_{\rm int}} \right)^2}.
\end{equation}
The inflation of measured velocity dispersion is most severe in systems sampled at large radii and those exhibiting high perspective rotations relative to their intrinsic dispersion. In Figure~\ref{fig:disp_effect} we compare this analytical prediction to mock datasets.

\subsubsection{Perspective Rotation + Intrinsic Velocity Gradient}
\label{sec: full_vidsp_impact}

We next consider effects on the observed velocity dispersions when introducing a linear gradient into the system. Replacing $\nabla v_{\rm{pers}}$ in Eq.~\eqref{eq: disp_factor} with $\nabla v_{\rm{meas}}$ from Eq.~\eqref{eq: strength} the velocity dispersion ratio becomes

\begin{equation}
\label{eq: rot_disp_factor}
\frac{\sigma_{\rm meas}}{\sigma_{\rm int}} = \sqrt{1 + L^2 \left( \frac{\nabla v_{\rm int}^2 +  \nabla v_{\rm pers} ^2 + 2 \cos{\theta}  \nabla v_{\rm int}   \nabla v_{\rm pers} } {\sigma_{\rm int}^2} \right)}.
\end{equation}
This results in a more complicated biasing which depends on the relative strength and alignment of $\boldsymbol{\nabla v_{\rm int}}$ and $\boldsymbol{\nabla v_{\rm pers}}$.

\subsection{Analytical Impact on Gradient SNR}
\label{ssec: grad_impact}

Dwarf galaxies are typically dispersion supported systems \citep[e.g.,][]{wheelerNospinZoneRotation2017a, delosreyesDwarfsVoidEnvironments2023a}. Detecting a velocity gradient in these galaxies is difficult as the intrinsic dispersion in these systems acts as an additional source of noise. The presence of a perspective gradient further complicates this matter. To assess this, we apply the line-of-sight velocity model from Eq.~\eqref{eq: pgrad_model} using the measured velocity gradient $\boldsymbol{\nabla v_{\rm meas}}$.

Following the matrix notation of \citet{hoggDataAnalysisRecipes2010}, we propagate observational uncertainties under a linear least-squares best fit (detailed in Appendix~\ref{sec:app_grad_cov}). For a symmetric and well-sampled system where velocity errors are uniform ($\sigma_i^2 = \sigma^2 = \sigma_{\rm int}^2 + \langle v_{\rm err}^2 \rangle$), the standard deviations in the fitted gradient components simplify to $\sigma_{\nabla v_{{\rm meas},(x,y)}} = \sigma / (L_{x,y}\sqrt{N})$. Thus, under idealized conditions and model assumptions, we would expect to measure a Signal-to-Noise Ratio ($\rm{SNR}$) for the measured gradient as

\begin{equation}
\label{eq: SNR}
{\rm SNR} = \frac{\nabla v_{\rm meas}}{\sigma} L\sqrt{N}.
\end{equation}
Under these assumptions the SNR of the gradient fit depends directly on the magnitude of the measured gradient $\nabla v_{\rm meas}$, which incorporates the vector addition described in \S\,\ref{ssec: grad_mag_impact}. However, in realistic systems these assumptions break down. In \S\,\ref{ssec: UMa2} we discuss a notable example where there is a meaningful difference between the application of perspective gradient subtraction and a direct correction to the data.

\section{Models and Mock Datasets}
\label{sec_data}

Having established the magnitude of perspective rotation in \S\ref{sec_mass} and Eq.~\eqref{eq: vpers}, we now turn to the kinematic analysis of Milky Way satellites. By applying the corrections in Eqs.~\eqref{eq:Pcorr}-\eqref{eq: pcorr_err} to individual stars, we disentangle perspective effects from intrinsic radial velocity gradients and the underlying velocity dispersion of the system. In this section we define the likelihood models and \textsc{dynesty} fitting procedures used to extract the kinematics (\S\ref{models}). We then introduce a suite of mock datasets (\S\ref{ssec: mocks}) to validate this statistical framework and test our analytical predictions prior to analyzing real data (\S\ref{sec:results}).

\begin{deluxetable}{lll}
\tablecaption{Gradient (G) Model Parameter Priors \label{tab:priors}}
\tablehead{
\colhead{Parameter} & \colhead{Prior Distribution} & \colhead{Units}
}
\startdata
$v_0$ & $\mathcal{U}(-500, 500)$ & $\mathrm{km\,s^{-1}}$ \\
$\sigma_{\mathrm{los}}$ & $\mathcal{U}(0, 20)$ & $\mathrm{km\,s^{-1}}$ \\
$\phi$ & $\mathcal{U}(0, 2\pi)$ & \rm{rad} \\
$\nabla v$ & $10\sqrt{\mathcal{U}(0, 1)}$ & $\mathrm{km\,s^{-1}\,r_h^{-1}}$ \\
$\nabla v_x$ & $\nabla v \cos \phi$ & $\mathrm{km\,s^{-1}\,r_h^{-1}}$ \\
$\nabla v_y$ & $\nabla v \sin \phi$ & $\mathrm{km\,s^{-1}\,r_h^{-1}}$ \\
\enddata
\tablecomments{Priors are the same for the no-gradient (NG) model except $\phi$ and $\nabla v$ are set to 0.}
\end{deluxetable}

\subsection{Velocity Gradient Likelihood Models}\label{models}

In both mock and observed datasets, we compute radial velocity gradients using both the corrected and uncorrected samples of individual radial velocity measurements.   We compare the uncorrected dataset, $v_{\rm meas}$, to that of the perspective corrected (PC) data, $v_{\rm PC}$. 

To characterize the underlying kinematics of the system, we evaluate our models using a standard Gaussian log-likelihood function. For a given velocity model $v_{\rm model}$, the log-likelihood is defined as
\begin{equation}
    \label{eq:loglike}
    \ln \mathcal{L} = 
    -\frac{1}{2} \sum_{i=1}^{N} \left[ \ln\left( 2\pi (\sigma_{\mathrm{los}}^2 + v_{\mathrm{err},i}^2) \right) 
    + \frac{(v_i - v_{\mathrm{model}})^2}{\sigma_{\mathrm{los}}^2 + v_{\mathrm{err},i}^2} \right],
\end{equation}
where $v_i$ and $v_{\rm err,i}$ are the measured (or perspective-corrected) velocities and velocity errors of individual stars, and $\sigma_{\mathrm{los}}$ is the system's intrinsic line-of-sight velocity dispersion. For the PC-corrected radial velocities, we propagate the uncertainties on the proper motion into the individual velocity errors.

We first consider a baseline 2-parameter no-gradient (NG) model characterized simply by a constant systemic velocity and uniform velocity dispersion. In this framework, the velocity model is $ v_{\mathrm{model, NG}} = v_0$. Following \citet{walker2007}, the velocity dispersions derived from this NG model on the uncorrected data do not account for perspective rotation and are directly comparable to those published in \citet{GEHA2026B}.

To assess the presence of spatial variations in the systemic velocity field, we expand our analysis to a 4-parameter linear gradient (G) model. We adopt the systemic velocity profile from Eq. (14) in \cite{sandford2025}, modifying the kinematic model to:
\begin{equation}
    v_{\mathrm{model, G}} = v_0 + x \ \nabla v_x + y  \nabla v_y.
\end{equation}
Here, $\nabla v_x$ and $\nabla v_y$ represent the linear velocity gradients parallel and perpendicular to the proper-motion axis, respectively. To maintain uniformity across a wide range of physical scales and distances, we perform our fits using dimensionless spatial coordinates scaled by the half-light radius ($r_h$). These dimensionless spatial units are defined as:
\begin{align}
    x &= \frac{\Delta \alpha_* \cos(\phi_t) + \Delta \delta \sin(\phi_t)}{r_h},\\
    y &= \frac{-\Delta \alpha_* \sin(\phi_t) + \Delta \delta \cos(\phi_t)}{r_h},
\end{align}
where $\phi_t$ is again the angle of the proper motion vector measured counter-clockwise East to North. This choice facilitates a direct comparison of the rotation gradient, which can be characterized by a single rotational amplitude, $\nabla v$, and position angle, $\phi$.

We adopt flat priors for most of our model parameters and list these values in Table~\ref{tab:priors}. \revision{For the rotation gradient, we draw the gradient's position angle from $\phi \sim \mathcal{U}(0, 2\pi)$ and place a uniform prior on the squared rotational amplitude, $(\nabla v)^2 \sim \mathcal{U}(0, 100)$~km$^2$~s$^{-2}~r_{\rm h}^{-2}$, ensuring a uniform prior density over a circular disk of radius $10$~km~s$^{-1}~r_{\rm h}^{-1}$ in the $\nabla v_x$--$\nabla v_y$ plane.} We then initialize our free parameters as $\nabla v_x = \nabla v \cos \phi$ and $\nabla v_y = \nabla v \sin \phi$.

We evaluate the parameter posteriors using the dynamic nested sampling \texttt{dynesty} package \citep{Speagle2020}. The runs are performed with 1024 initial live points, utilizing the random walk sampling method for conditioning bounds (\texttt{sample=`rwalk'}). We apply our fitting procedure to both the measured and PC datasets. The resulting PC fit parameters, along with the gradient shifts relative to the measured data, are presented in Table~\ref{tab: fits}.

\begin{figure*}[t!]
\centering
\includegraphics[width=\textwidth]{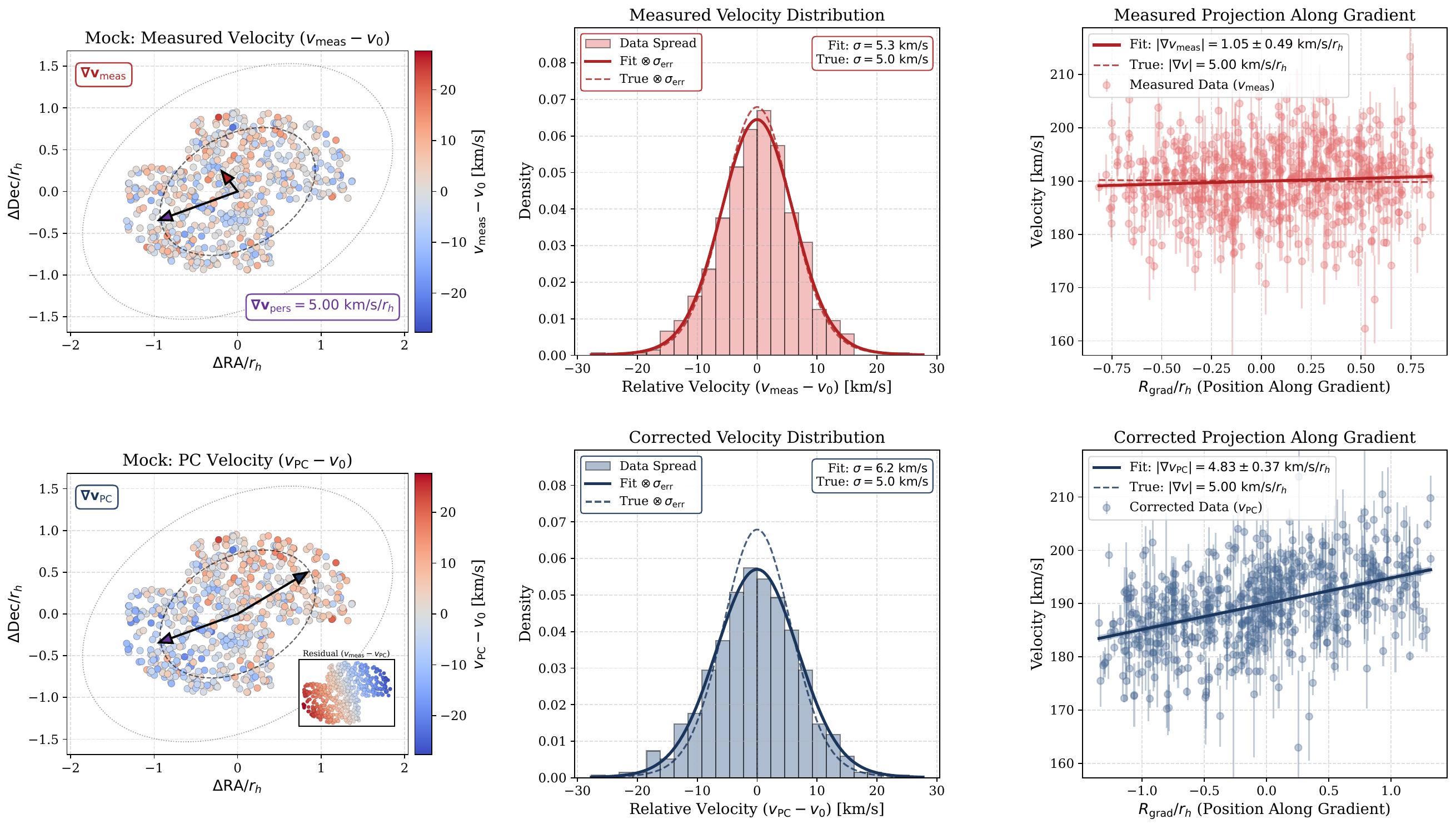}
\caption{Kinematic analysis of a mock dataset comparing uncorrected measured kinematics (top) to perspective-corrected kinematics (bottom). \textbf{Left:} Spatial maps of relative line-of-sight velocities, with arrows denoting the fitted gradient magnitude and direction. The inset displays the subtracted residual resulting from the perspective correction. \textbf{Middle:} 1D velocity histograms are overplotted with the \revision{error convolved} fitted dispersion (solid-line) along with the true distribution (dashed-line). \textbf{Right:} Stellar velocities projected along the fitted gradient axis. 
In this fiducial mock realization the injected intrinsic and perspective gradients are nearly anti-aligned, destructive interference heavily suppresses the observed rotation. Perspective correction removes this cancellation and unmasks the true gradient resulting in a broadened line-of-sight velocity distribution that subtly inflates the velocity dispersion.}
\label{fig:mock}
\end{figure*}

\subsection{Mock Dataset}
\label{ssec: mocks}

To validate this statistical framework and confirm our analytical predictions, we generate a suite of mock datasets. We define the spatial distribution of each mock system by sampling stellar positions from a uniform disk. These models incorporate a variable axis ratio \revision{$q \in [0.5, 1.0]$} and position angle to mimic the spatial ellipticity of real stellar satellites. For each simulated star, the intrinsic radial velocity is assigned using the kinematic components of the gradient model defined in \S\ref{models}. To emulate the observational effects described in \S\ref{sec_mass}, we then inject an artificial perspective gradient across the simulated field of view \revision{by selecting a linear gradient $\nabla v_{\mathrm{pers}}$ and adding it directly to the intrinsic stellar velocities}. Finally, we perturb these theoretical velocities using a log-normal error distribution chosen to reflect the typical $\approx 2\ \mathrm{km\,s^{-1}}$ uncertainties of the Keck/DEIMOS sample described in \S\,\ref{ssec:keck_dataset}.

Throughout this study, we define a baseline fiducial model characterized by an intrinsic velocity dispersion of $\sigma_{\rm int} = 5\;\mathrm{km\;s^{-1}}$, an intrinsic gradient magnitude of $\nabla v_{\rm int} = 5\;\mathrm{km\;s^{-1}\;r_h^{-1}}$\revision{, a spatial sampling limit of $r_{\rm max} = 2\,r_h$, and typical observational velocity uncertainties drawn from a log-normal distribution with median $v_{\rm err} \approx 2\;\mathrm{km\;s^{-1}}$}. This choice places the model at the high end of velocity dispersions and spatial gradients observed in UFDs, serving as an effective upper bound for these predominantly dispersion-dominated systems. To evaluate our pipeline's parameter recovery, characterize statistical scatter, \revision{and verify our analytical predictions across different observational regimes, we generate additional stochastic realizations across a broader parameter grid spanning $\nabla v_{\rm int} \in \{0, 1, 2, 3, 5\}\;\mathrm{km\;s^{-1}\;r_h^{-1}}$, $\sigma_{\rm int} \in \{1, 2, 3, 5\}\;\mathrm{km\;s^{-1}}$, spatial sampling limits $r_{\rm max} \in \{2, 5\}\,r_h$, and $v_{\rm err}\in\{0.1,2\}$\kms. For each grid point, we draw the sample size $N$ log-uniformly between $40$ and $1000$ stars and repeat trials until convergence is reached or we reach a maximum of $1000$ trials.}

In Figure~\ref{fig:mock}, we highlight one representative realization of this fiducial model where we inject a perspective gradient also of $\nabla v_{\mathrm{pers}} = 5\ \mathrm{km\,s^{-1}\,r_h^{-1}}$. As established by the geometric condition in Eq.~\eqref{eq: accuracy_condition}, this specific setup represents an unfavorable alignment where the intrinsic and perspective gradient vectors are significantly anti-aligned. This example illustrates how uncorrected perspective rotation can destructively cancel and artificially mask a true intrinsic velocity gradient. The left panels display the spatial velocity maps before correction and the residual map showing the effect of perspective correction. Since the competing gradients largely cancel in the uncorrected data, the measured map shows little organized rotation. The middle panels illustrate the resulting impact on the 1D velocity distributions. Unmasking the intrinsic gradient broadens the overall velocity spread, causing a simple no-gradient (NG) model to artificially inflate the measured dispersion of the corrected data. Finally, the right panels project the stellar velocities along the gradient axis to quantify this kinematic recovery. While the raw data yields a heavily suppressed apparent gradient, the perspective correction faithfully reconstructs the true magnitude and direction of the injected gradient.

\section{Observed Impact of PC}
\label{sec:results}

We now examine the effects of perspective corrections on the velocity dispersions and velocity gradients in the Keck/DEIMOS Stellar Archive \citep{GEHA2026A}, and compare to expectations from mock datasets. 

We first introduce the observational dataset (\S\,\ref{ssec:keck_dataset}), and assess the impact of perspective corrections on the measured velocity dispersion (\S\,\ref{ssec: vdisp_impact_N}). Next we consider the impact on the recovered linear velocity gradient (\S\,\ref{ssec: vrgrad_impact_N}).  Finally, we highlight specific cases where correcting for perspective rotation made a significant impact (\S\,\ref{ssec: pc_systems}). 

\subsection{The Keck/DEIMOS Stellar Archive}
\label{ssec:keck_dataset}

We apply our perspective correction formalism to Milky Way satellite galaxies and globular clusters in the Keck DEIMOS Stellar Archive \citep{GEHA2026A} and highlight cases where the correction for perspective rotation impacts these results.   The Keck DEIMOS Stellar Archive  (KDSA) provides a homogeneous reduced dataset of $\approx 22,000$ stars with velocity errors of order 2\kms.   We adopt similar quality cuts to the dynamical analysis in \cite{GEHA2026B}, requiring membership probability $P_{\rm mem}>0.5$ and \revision{only including stars without velocity variability} ($P_{\mathrm{mem\_novar}} = 1$).  We again adopt the photometric quantities of each system from v1.0.1 of \citet{LVDB2025}.  We consider only Keck/DEIMOS stars within the $2r_{h}$ ellipse and require that a stellar system have a minimum of $N=10$ \revision{stars} for velocity dispersions and $N=40$ stars to be considered in our gradient analysis. 

\subsection{Observed Impact on Velocity Dispersion}
\label{ssec: vdisp_impact_N}
Selecting systems with at least 10 member stars from the Keck/DEIMOS database yields a sample of 28 Milky Way satellite galaxies and 30 globular clusters for our analysis. We use the non-gradient (NG) model described in \S\,\ref{models} to compute the radial velocity dispersion of each system before and after perspective correction. Our uncorrected dispersions agree well with those derived by \citet{GEHA2026B} from the same dataset.

\begin{figure}[!t]
\centering
\includegraphics[width=\linewidth]{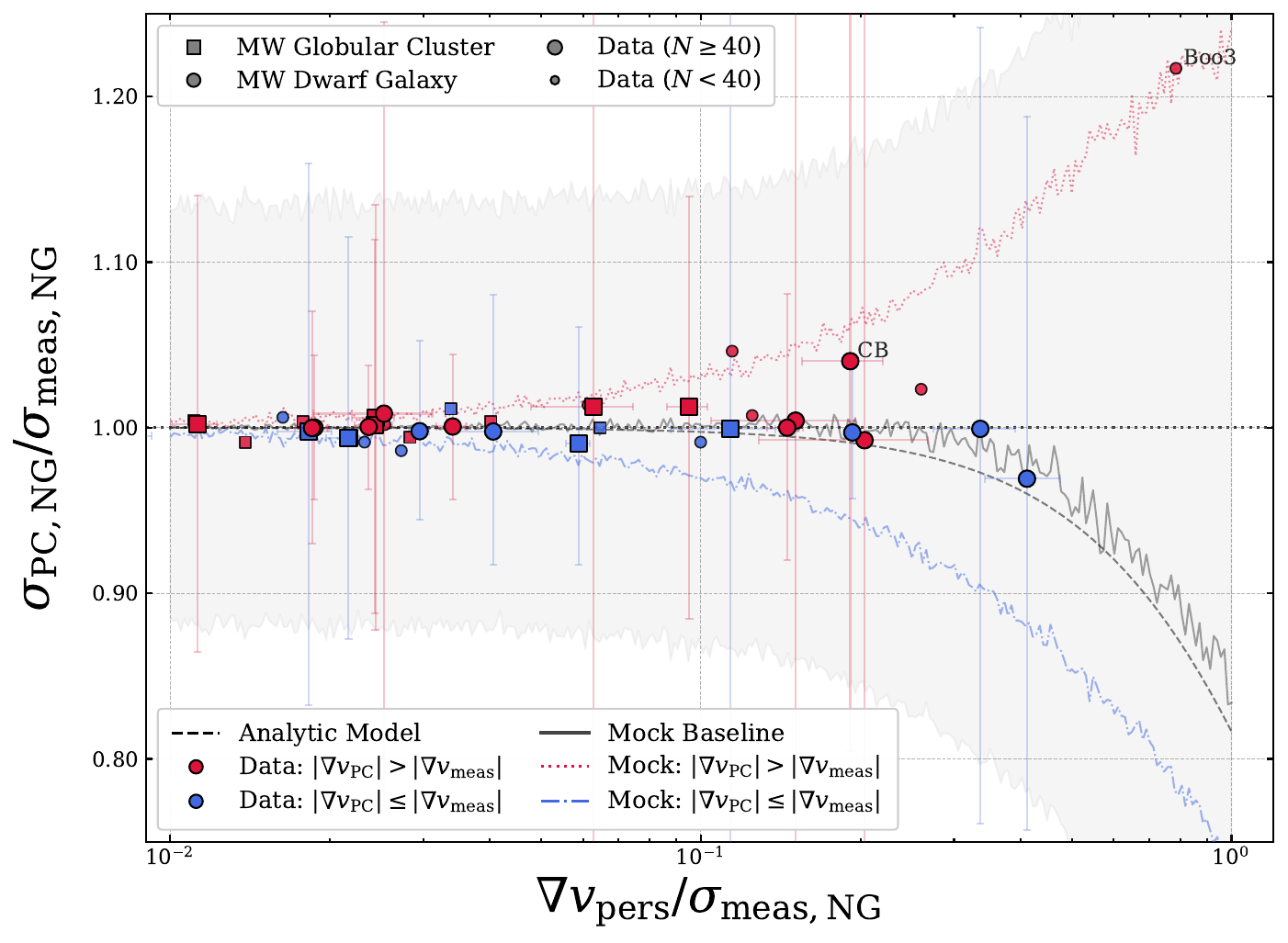}
\caption{The ratio of the perspective-corrected (PC) to measured velocity dispersion under the non-gradient (NG) model ($\sigma_{\rm PC, NG}/\sigma_{\rm meas, NG}$) as a function of the dispersion-normalized perspective velocity gradient ($\nabla v_{\rm perspective}/\sigma_{\rm meas, NG}$). The data-points rely solely on the NG model, however, they have been color-coded by the change in the magnitude of the measured velocity gradient along the direction of the perspective gradient. The gray shaded band encompasses the $1\sigma$ scatter of the baseline mock trials fiducial model, with the solid gray line tracking the median. Dotted lines denote the medians of the respective color-coded subsets.}
\label{fig:disp_effect}
\end{figure}

In Figure~\ref{fig:disp_effect}, we plot the ratio of the pre- and post-correction velocity dispersion as a function of the dispersion-normalized perspective gradient. Additionally, we overplot results from our \textit{fiducial model} mock trials with $r_{\rm max} = 2 r_h$. Given that our Keck sample is dispersion-dominated, this configuration acts as an effective theoretical bound.

Although the gradient (G) model is not used to compute velocity dispersions, we color-code our observed points and mock subsets by the change in the magnitude of the measured gradient ($\nabla v$). This qualitatively demonstrates our prediction from \S\,\ref{sec: vdisp_impact} that a larger net spatial gradient systematically drives greater dispersion inflation. Our exact analytical formulation (Eq.~\eqref{eq: rot_disp_factor}) provides an accurate description of this behavior.  Shown in Figure~\ref{fig:disp_effect}, the analytical predictions directly track the median behavior of both our baseline mock realizations across more than three orders of magnitude in normalized gradient strength ($\nabla v_{\mathrm{perspective}} / \sigma_{\mathrm{meas, NG}}$). The slight offset is driven by ellipticity and not present when considering circular models with $q=1$.

To confirm the accuracy of this analytical model beyond our baseline fiducial setup ($\sigma_{\rm int} = \nabla v_{\rm int} = 5\;\mathrm{km\;s^{-1}}$), \revision{we evaluate our simulated dispersion ratios across the broader grid of intrinsic gradients ($\nabla v_{\rm int}$), velocity dispersions ($\sigma_{\rm int}$), spatial sampling limits ($r_{\rm max}$, which directly sets the characteristic projection scale length $L^2 = \langle x_{\parallel}^2 \rangle$), and velocity uncertainties ($v_{\rm err}$) introduced in \S\ref{ssec: mocks}}. Across all tested kinematic regimes and spatial coverage limits, the simulated dispersion ratios strictly adhere to Eq.~\eqref{eq: rot_disp_factor}, confirming that our analytical framework robustly predicts gradient-induced dispersion inflation. \revision{Further sensitivity tests varying $v_{\rm{err}}$ demonstrate that while this bias is always present, reducing $v_{\rm{err}}$ primarily heightens its statistical impact on dynamically cold systems with $v_{\rm{err}}\geq \sigma_{int}$}.

For systems where perspective effects are negligible ($\nabla v_{\mathrm{pers}} / \sigma_{\mathrm{meas, NG}} < 10^{-1}$), the correction alters the velocity dispersion by less than 1\%. The vast majority of dwarf galaxies and globular clusters in our sample cluster tightly around this regime, with perspective corrections modifying the inferred velocity dispersions by less than 3\%. Among the $N \geq 40$ sample the maximal shift observed was just 4\% (Coma Berenices). The systematic offset only becomes pronounced as the perspective gradient approaches the magnitude of the measured dispersion, resulting in shifts of up to 20\% when this ratio reaches order-unity ($\nabla v_{\mathrm{perspective}} / \sigma_{\mathrm{meas, NG}} \sim 1$), as seen in the extended satellite Boötes III (which we discuss in detail in \S\ref{ssec: Boo3}). 

Across all cases in our sample (including extreme systems like Boötes III) the magnitude of this dispersion shift remains comfortably within the $1\sigma$ observational measurement uncertainties. However, we emphasize that perspective rotation introduces a deterministic systematic bias rather than random measurement error. While historical velocity dispersions derived without perspective corrections remain statistically consistent within current observational error budgets, uncorrected perspective rotation systematically biases the inferred velocity dispersions (and consequently the derived dynamical masses).  Especially as observational errors improve, perspective corrections are important for unbiased mass estimation.

\subsection{Observed Impact on Velocity Gradients}
\label{ssec: vrgrad_impact_N}

Selecting systems with 40 or more Keck/DEIMOS member stars \revision{within 2 $r_h$} provides us with \revision{13} Milky Way satellite galaxies and \revision{15} globular clusters to perform our linear-gradient analysis. In general, the perspective correction induces a proportional shift in the measured gradient along the axis of proper motion, leaving the perpendicular axis unaffected. This behavior is evident because $\nabla v_{\mathrm{perspective}}$ is nearly identical to $\nabla v_{x,\mathrm{meas}} - \nabla v_{x,\mathrm{PC}}$, while $\nabla v_{y,\mathrm{meas}} - \nabla v_{y,\mathrm{PC}}$ is approximately zero for most systems (Table~\ref{tab: fits}). 

While broadly equivalent in simple cases, we emphasize that applying a perspective correction at the data level by modifying each star's velocity directly is not identical to subtracting a perspective gradient vector post-fit \citep[e.g.,][]{sandford2025}. Direct star-by-star corrections allow the likelihood framework to properly propagate individual velocity uncertainties and account for non-uniform spatial sampling across the system (e.g., UMa2 \S\ref{ssec: UMa2}). Correcting the dataset directly both minimizes artificial inflation of the inferred velocity dispersion and decouples the correction from the assumption of a solid-body rotation profile. This yields a perspective-corrected stellar sample that can be evaluated against arbitrary kinematic profiles.

\begin{figure}[!t]
\centering
\includegraphics[width=\linewidth]{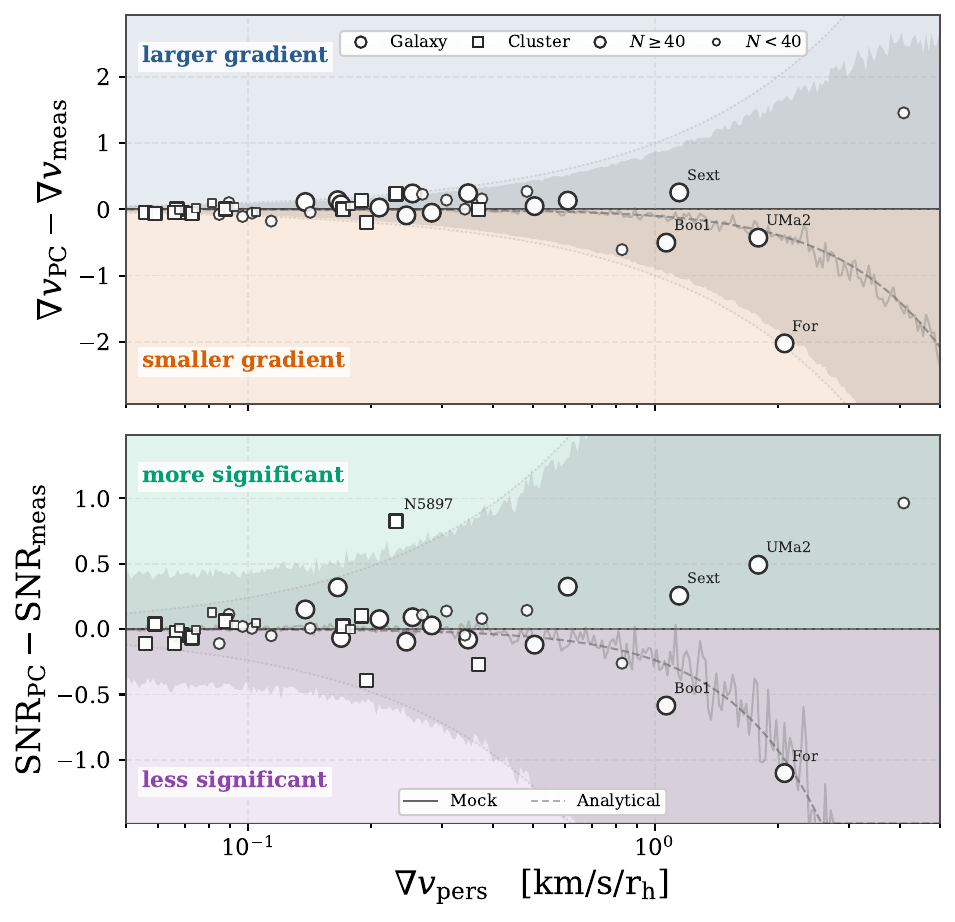}
\caption{Residual differences in velocity gradient magnitude (top) and the SNR (bottom) plotted against the perspective velocity gradient $\nabla v_{\text{perspective}}$. The fiducial model mock is over-plotted along with the corresponding analytic prediction. The gradient residual is computed using Eq.~\eqref{eq: avg_v} (median) and Eq.~\eqref{eq: v_bounds} (bounds). The SNR residual is computed using  Eq.~\eqref{eq: SNR}. The shift in magnitude depends on the strength of perspective rotation and its relative alignment. This is also true for SNR but more subtle and in the case of UMa2 we see a smaller but more significant gradient.}
\label{fig:gradient_effect}
\end{figure}

Figure~\ref{fig:gradient_effect} illustrates the changes in the linear velocity gradient magnitude ($\nabla v$) and its associated signal-to-noise ratio (SNR) as a function of the perspective gradient. The gradient magnitude is defined as the mean of the posterior distribution. The SNR is computed as the Mahalanobis distance \citep{Mahalanobis1936} of the mean gradient from the origin, effectively normalizing the mean gradient magnitude by its covariance\footnote{\revision{Because this SNR is evaluated in the two-dimensional gradient space, it follows a $\chi$ distribution with two degrees of freedom and does not map directly onto standard one-dimensional Gaussian significance levels.}}. Each of these quantities in addition to the Bayesian Evidence $\Delta \log{\mathcal{Z}}\equiv \Delta \log{\mathcal{Z}}_G-\Delta \log{\mathcal{Z}}_{NG}$ can be found in Table~\ref{tab: diagnostic_metrics}.

In Figure~\ref{fig:gradient_effect}, we overlay the median shift and 1$\sigma$ uncertainties derived from the fiducial mock realization discussed previously. We also include analytical lines illustrating the average expected shift specifically for the gradient magnitude Eq.~\eqref{eq: avg_v} and its associated bounds Eq.~\eqref{eq: v_bounds}. Across the full suite of mock samples and empirical data, the observed change in gradient magnitude aligns well with our analytical expectation. This magnitude shift is driven not only by the perspective gradient itself, but also by the intrinsic gradient ($\nabla v_{\mathrm{int}}$) and their relative alignment. As shown in the top panel of Figure~\ref{fig:gradient_effect}, the most significant changes occur when intrinsic and perspective gradients \revision{are aligned or anti-aligned, as in Fornax, whose aligned gradients place it along the theoretical lower bound (more on Fornax in \S\,\ref{ssec: Fornax}).}

Regarding the change in SNR (bottom panel of Figure~\ref{fig:gradient_effect}), we again find good agreement between our suite of mock realizations and the analytical expectations of Eq.~\eqref{eq: SNR}. Larger shifts in SNR typically occur in systems with larger perspective gradients, though they also depend heavily on the magnitude of the intrinsic gradient, the intrinsic dispersion ($\sigma_{\mathrm{int}}$), the velocity error ($v_{\mathrm{err}}$), and the sample size ($N$). However, within our empirical sample, we find that many of the idealized assumptions listed in \S\,\ref{ssec: grad_impact} break down, preventing us from achieving the theoretical SNR. Most notably, the data often violate the model assumption of a uniform dispersion and a strictly linear velocity gradient. This is demonstrated by the fact that only a handful of systems statistically prefer a linear gradient model ($\Delta \log{\mathcal{Z}}>0$). A notable deviation from our theoretical expectations is Ursa Major II (UMa2), where we observe a minor reduction in gradient magnitude paired with a significant increase in SNR. In \S\,\ref{ssec: UMa2} we discuss this system in more detail.

\subsection{Perspective-Critical Systems}
\label{ssec: pc_systems}

\begin{figure*}[!t]
\centering
\includegraphics[width=0.8\textwidth]{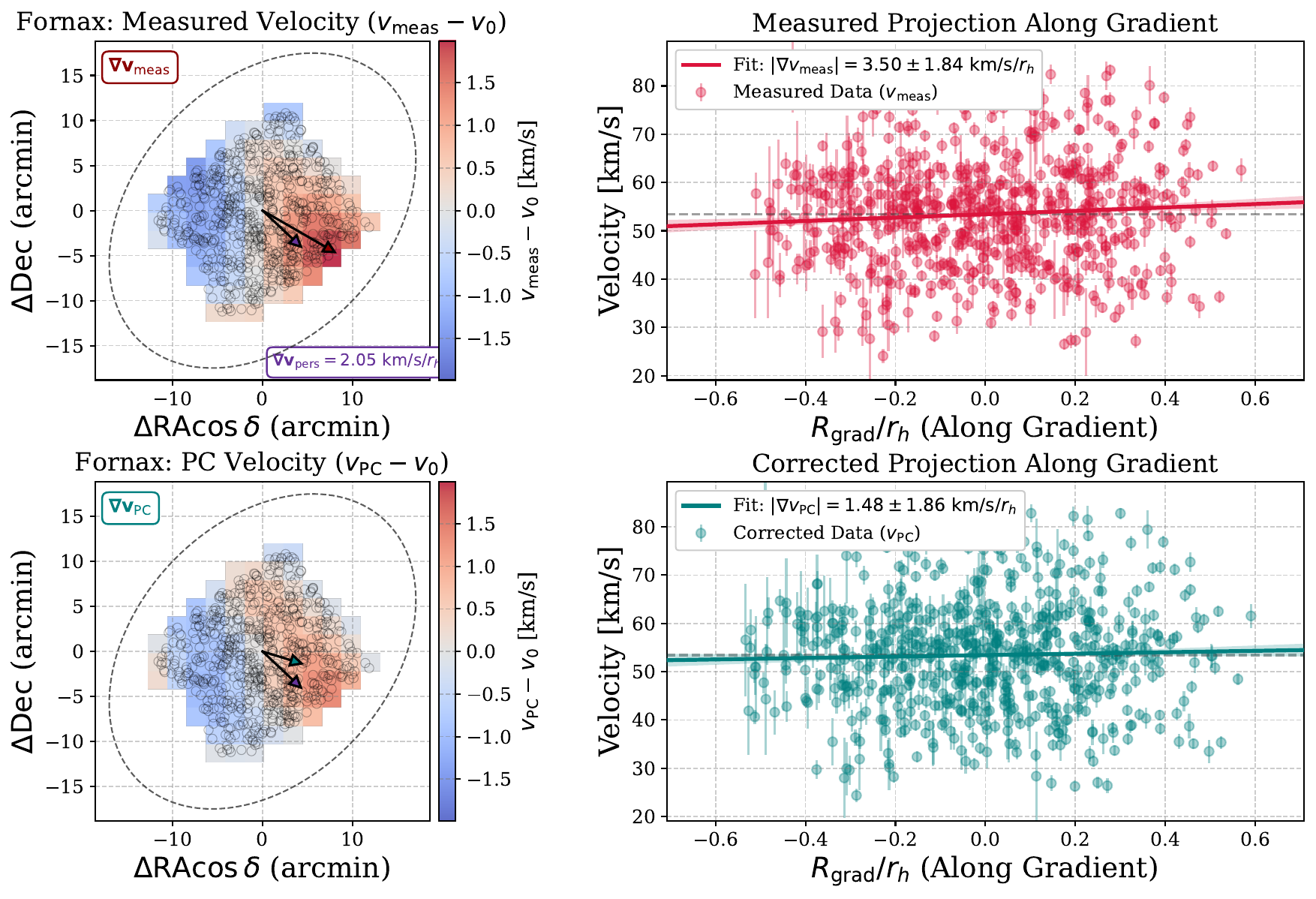}
\caption{Kinematic analysis of Fornax comparing uncorrected measured kinematics (top) to perspective-corrected kinematics (bottom). \textbf{Left:} Gaussian-smoothed spatial maps of relative line-of-sight velocities, with arrows denoting the fitted gradient and proper motion direction. \textbf{Right:} Stellar velocities projected along the fitted gradient axis. Fornax’s bulk transverse motion constructively inflates its uncorrected rotation signal. Applying perspective correction removes this geometric artifact, revealing a velocity gradient consistent with zero.}
\label{fig:Fornax}
\end{figure*}

\subsubsection{Dispersion Enhancement:  Boötes III}
\label{ssec: Boo3}
Boötes III exhibits the most dynamically significant perspective gradient of any Milky Way satellite aside from Sagittarius and the LMC (Figure~\ref{fig:rank_order_vpers}). Recent work by \citet{liBootesIIITidally2026} reported a sharply reduced velocity dispersion of $1.7^{+1.0}_{-0.9} \; \rm{km \; s^{-1}}$. Their dataset was not corrected for perspective effects, though the authors acknowledged its potential impact on the system's dynamics. 

Using a Keck/DEIMOS dataset of just 16 member stars, we recover a similar gradient but measure a much larger dispersion of $\sigma_{\rm{meas,NG}} = 5.2^{+2.1}_{-1.7} \; \rm{km \; s^{-1}}$. Applying the perspective correction significantly enhances the gradient and therefore the velocity dispersion, yielding $\sigma_{\rm{PC,NG}} = 6.3^{+2.3}_{-1.8} \; \rm{km \; s^{-1}}$. Explicitly modeling a linear gradient results in a dispersion of $\sigma_G \sim 4.5 \; \rm{km \; s^{-1}}$ in both the corrected and uncorrected cases. While our current dataset is insufficient to resolve this discrepancy, these results underscore the critical role that perspective rotation plays in the dynamics of Boötes III.

\subsubsection{False Gradient: Fornax dSph}
\label{ssec: Fornax}

In some cases, the measured velocity gradient is largely due to perspective rotation. This motivated \citet{kaplinghat2008} to pose the question: if an observed linear gradient in a dwarf spheroidal (dSph) galaxy is purely an artifact of perspective rotation, what bulk proper motion does that imply? Applying this reasoning to the Fornax dSph, they found that the inferred proper motion agreed well with direct astrometric measurements. Similarly, \citet{Hammer2018} observed that Fornax’s velocity field resembles solid-body rotation and also suggested that the signal may be perspective in origin. \revision{More recently, \citet{martinez-garcia2023} combined \textit{Gaia} DR3 proper motions with spectroscopic line-of-sight velocities to explicitly test the perspective origin of previously reported gradients in Fornax. They reproduced the uncorrected line-of-sight velocity gradient reported by \citet{walker2008} and demonstrated that its alignment with Fornax's bulk proper motion points to a projection-induced origin. However, after subtracting the systemic three-dimensional motion of the galaxy, they still detected a weak residual internal gradient which they noted is consistent within the uncertainties with the chemo-dynamical rotation pattern reported by \citet{delpino2017}.}

Figure~\ref{fig:Fornax} displays the results of our kinematic fit for the Fornax dSph. In the uncorrected data, we detect a $1.8\sigma$ gradient of $\nabla v_{\rm{meas}} = 3.5 \pm 1.8 \; \rm{km \; s^{-1} \; r_h^{-1}}$ aligned with the direction of the system's proper motion. Applying a perspective correction reduces this to an insignificant $0.8\sigma$ signal of $\nabla v_{\rm{PC}} = 1.5 \pm 1.9 \; \rm{km \; s^{-1} \; r_h^{-1}}$. \revision{Although the nominal uncorrected gradient exceeds the theoretical perspective contribution of $\nabla v_{\rm{pers}} = 2 \; \rm{km \; s^{-1} \; r_h^{-1}}$, the two values are consistent within $1\sigma$, and the perspective-corrected gradient is statistically indistinguishable from zero. Thus, our data do not require an additional intrinsic velocity gradient and our corrected amplitude remains consistent within its uncertainties with the low-level residual gradient found by \citet{martinez-garcia2023}.}

\subsubsection{Masked Gradient: Ursa Major II}
 \label{ssec: UMa2}
Ursa Major II has long been considered a candidate for internal rotation, initially motivated by an east--west gradient in its line-of-sight velocity field \citep{simon07a}. Although this kinematic signature is sometimes attributed to tidal disruption, testing for true intrinsic rotation requires disentangling geometric effects. \citet{wheelerNospinZoneRotation2017a} subsequently searched for a velocity gradient in the system, but their small sample ($N=20$) prevented a statistically significant detection. Moreover, their analysis did not account for perspective rotation.

With our larger sample of 65 \revision{DEIMOS} member stars, we measure a velocity gradient of $\nabla v_{\rm meas}=4.6\pm3.4\;{\rm km\,s^{-1}\,r_h^{-1}}$ before correcting for perspective rotation. Applying the perspective correction on a star-by-star basis yields $\nabla v_{\rm PC}=4.2\pm3.1\;{\rm km\,s^{-1}\,r_h^{-1}}$. Although the best-fit gradient magnitude decreases slightly, the SNR increases from $1.5\sigma$ to $2\sigma$ after the correction and the difference in Bayesian evidence increases from $\Delta\log\mathcal{Z}=-1.5$ to $-0.4$. Accounting for perspective rotation moves the data substantially closer to favoring a model with an intrinsic velocity gradient. This behavior highlights the importance of applying perspective corrections directly to the individual stellar velocities rather than subtracting the perspective gradient from the measured gradient.  We \revision{will} explore the significance of internal gradients in a future paper.

\section{Perspective Correction in the Future}
\label{sec:future}
\subsection{Upcoming Surveys}
\label{ssec:future_surveys}

In the preceding section, we demonstrated that perspective rotation can subtly, but systematically, alter the measured velocity dispersion of a stellar system. While this effect is generally small compared to the kinematic shifts introduced by true intrinsic rotation (a topic we will address in a forthcoming paper), accounting for perspective rotation requires no added complexity to the underlying kinematic model.

We advocate for applying perspective corrections to individual star radial velocity measurements of Milky Way stellar satellites, analogous to how current studies apply a heliocentric correction.  A natural concern is whether applying this correction introduces meaningful additional uncertainty into the final radial velocity measurements.   Using Eq.~\eqref{eq: pcorr_err}, we compute the propagated error from the perspective correction (based on the Gaia DR3 proper motions and distances as listed in \citet{LVDB2025}), $\sigma_{\Delta_p}$, for the sample evaluated in \S\,\ref{ssec: vdisp_impact_N}, and compare it directly to the instrumental radial velocity error, $v_{\text{err}}$.   For the dwarf galaxies in our sample, we find a median $v_{\text{err}}$ of approximately $2 \; \rm{km\; s^{-1} }$, while the perspective error $\sigma_{\Delta_p}$ is negligible at less than $0.01 \; \rm{km\; s^{-1} }$. Similarly, for the globular clusters in our sample, the median $v_{\text{err}}$ is approximately $1.5 \; \rm{km\; s^{-1} }$, with an even smaller perspective error of less than $0.001 \; \rm{km\; s^{-1} }$.   Because these errors \revision{are typically added} in quadrature, the inflation of the final measurement uncertainty is insignificant.

While our Keck/DEIMOS sample \citep{GEHA2026A} provides some of the most competitive radial velocity measurements currently available, the next generation of spectroscopic surveys will push instrumental precision to unprecedented limits. \revision{For example, the upcoming Via Project's \citep{via2026} dedicated Dwarf Galaxy Survey targets radial velocity precisions of order $0.1 \; \rm{km\; s^{-1} }$.  This should be sufficient to resolve the internal kinematics of the faintest Milky Way ultra-faint dwarfs \citep{thibodeaux2026a}.} As instrumental errors shrink, failing to account for perspective rotation will represent a fractionally larger source of systematic bias.

\begin{figure}[!t]
\centering
\includegraphics[width=\linewidth]{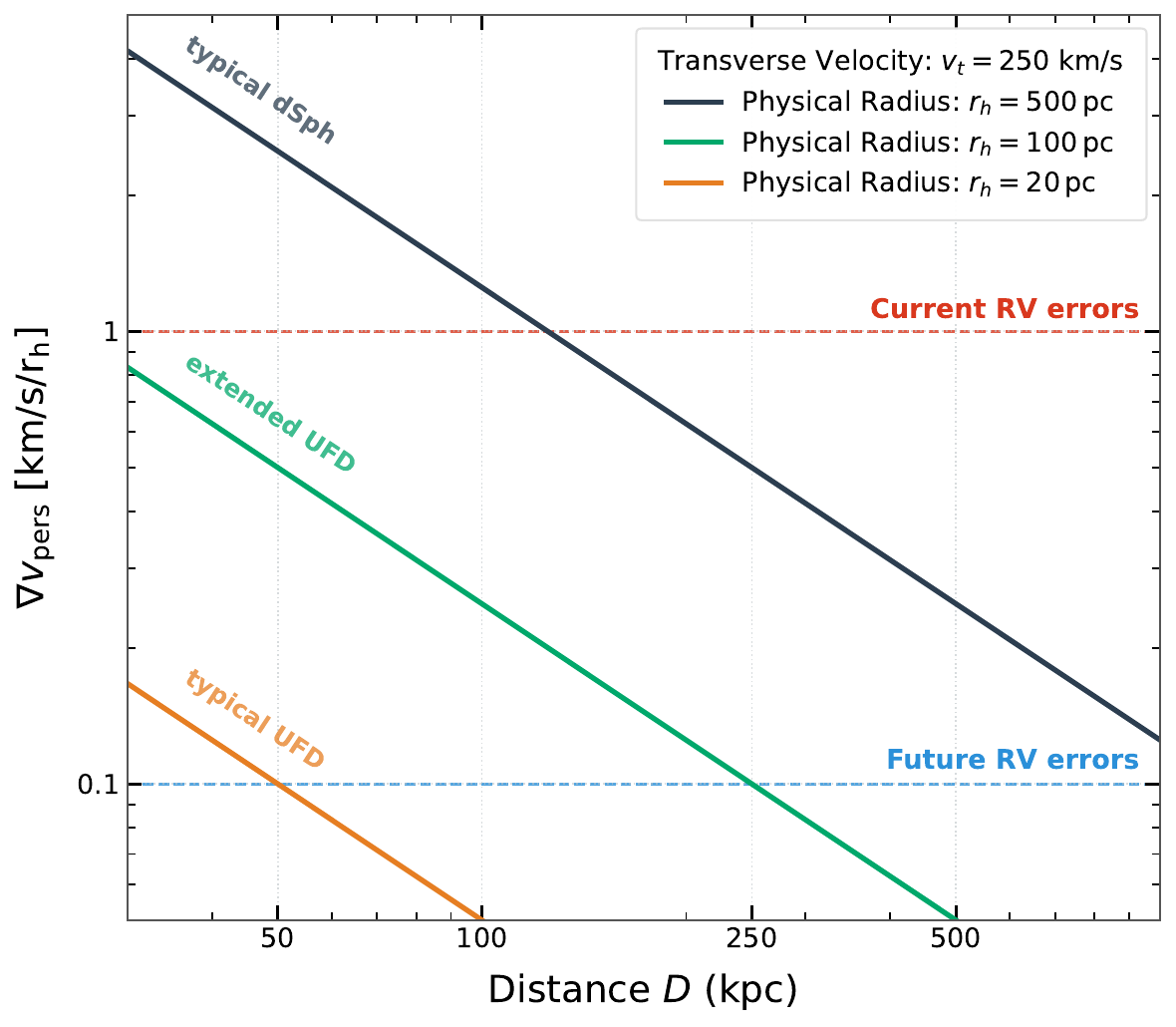}
\caption{Perspective rotation, $\nabla v_{\mathrm{pers}}$, as a function of distance, $D$. Solid curves assume a characteristic Milky Way transverse velocity of $v_t = 250~\mathrm{km~s}^{-1}$ across three physical radii representative of different systems. Dashed lines represent the radial velocity noise floors for current (red, e.g., DEIMOS) and future (blue, e.g., VIA) spectroscopic surveys. Beyond $250~\mathrm{kpc}$, perspective rotation becomes negligible for medium to small galaxies unless kinematic sampling extends significantly beyond the half-light radius.}
\label{fig: intuition}
\end{figure}

Figure~\ref{fig: intuition} illustrates the magnitude of this effect compared to current and future instrumental noise floors. Perspective rotation is critical to account for in nearby ($<100$\,kpc) and/or extended satellites ($>500$\,pc). However, it becomes safely negligible for most systems beyond $250\text{ kpc}$, provided the transverse velocity does not significantly exceed $250\text{ km/s}$ ($\mu \approx 0.2\text{ mas/yr}$) and kinematic sampling remains within a few half-light radii.

For all other targets, given that perspective rotation can systematically bias kinematic profiles without meaningfully inflating the error budget, we strongly recommend applying this simple correction to individual radial velocity samples within $\sim 250$\,kpc. In the next section we provide a simple tool to facilitate this correction.

\subsection{Software Package: \texttt{persprot}}\label{ssec:persprot}

In the previous section, we emphasized the importance of including perspective corrections when computing the radial velocity dynamics of stellar systems. To aid in this process, we introduce \texttt{persprot}. This lightweight Python module offers two key capabilities: (1) it computes the perspective gradient $(\nabla v_{\rm{pers}})$ and its position angle using Eq.~\eqref{eq: vpers}, and (2) it computes the individual-star perspective correction $(\Delta_p)$ and its associated uncertainty $(\sigma_{\Delta_p})$ using Eq.~\eqref{eq:pcorr} and Eq.~\eqref{eq: pcorr_err}, respectively\revision{, or directly returns the perspective-corrected line-of-sight velocities and propagated uncertainties}. Computing these values requires the centroid of the stellar system $(\alpha_0, \delta_0)$, the bulk proper motion components $(\mu_{\alpha*}, \mu_\delta)$ \revision{and their correlation coefficient ($\rho_{\mu_{\alpha*},\mu_\delta}$)}, and the distance to the system $(D)$.

These quantities and their associated uncertainties may be input directly by the user. Alternatively, the user may simply provide the name of the stellar system, in which case these quantities will be drawn directly from the most recent version of the \citet{LVDB2025} Local Volume Database (LVDB). Once these system parameters are specified, calculating the perspective correction requires only arrays containing the right ascension and declination for each measured line-of-sight velocity. \revision{By default, \texttt{persprot} returns the per-star $\Delta_p$ and diagonal uncertainties $\sigma_{\Delta_p}$ (which are added in quadrature to the individual velocity measurement errors). Because uncertainties in the shared systemic distance and proper motion induce spatially correlated errors across the stellar sample, \texttt{persprot} also provides an option (\texttt{return\_cov=True}) to return the full $N \times N$ covariance matrix of the perspective corrections (and of the resulting perspective-corrected velocities) for use in joint or high-precision dynamical modeling.}

This tool and associated documentation \revision{are} publicly available at: \url{https://github.com/ahicks778/persprot}.

\section{Summary}\label{sec:conclusion}
This study examines how perspective rotation affects measured radial velocity gradients and velocity dispersions throughout the Milky Way satellite population. In \S\,\ref{sec_theory} we begin our study by describing perspective rotation and why it naturally arises in nearby systems. We provide several key resources for the community:

\begin{itemize}
    \item We re-derive the expression from \citet{vandeven2006} for computing the perspective correction ($\Delta_p$) for individual radial velocities in Eq.~\eqref{eq:pcorr}.
    \item We provide a similar expression for computing the errors associated with this perspective correction ($\sigma_{\Delta_p}$) in Eq.~\eqref{eq: pcorr_err}.
    \item We compute the perspective gradient ($\nabla v_{\rm{pers}}$) using Eq.~\eqref{eq: vpers} for all confirmed Milky Way satellites and provide a list of the systems most likely to be affected by perspective rotation (Figure~\ref{fig:rank_order_vpers}).
    \item We provide a lightweight tool \texttt{persprot} that may be used to automatically compute each of the quantities listed above.
\end{itemize}

In \S\,\ref{sec: analytical_pred} we derive analytical predictions for the impact of perspective correction. In \S\,\ref{sec_data} we describe our methods for computing and quantifying radial gradients and introduce our mock dataset. In \S\,\ref{sec:results} we apply this method to the Keck/DEIMOS stellar archive and mock data.  Our findings are summarized as follows:

\begin{itemize}
    \item \textbf{Radial gradients may be perspective artifacts:} Perspective rotation can mimic a true gradient. In the Fornax dSph, applying the perspective correction reduces a perceived velocity gradient from a $1.8\sigma$ significance down to a negligible $0.8\sigma$ significance, demonstrating that the uncorrected gradient is primarily induced by perspective rotation.

    \item \textbf{Intrinsic gradient signals may be masked:} Perspective rotation does not always fabricate a false gradient. It can also actively mask true underlying kinematics. In systems such as Ursa Major~II, applying our perspective correction substantially boosts the statistical significance of a radial velocity gradient.
    
    \item \textbf{Velocity dispersions generally remain stable:} For the vast majority of the Keck/DEIMOS sample, correcting for perspective rotation affects the inferred velocity dispersions by less than 3\%. Therefore historical measurements without this correction remain largely robust.

    \item \textbf{Data-level correction is essential:} While subtracting a perspective rotation vector from a fitted gradient is equivalent in principle, it assumes that the position angle of the intrinsic gradient is constant with radius. To account for realistic stellar samples with non-uniform radial coverage and ensure robust gradient detection, we strongly recommend applying perspective corrections directly to individual stellar velocities prior to kinematic modeling.
\end{itemize}

Finally, in \S\,\ref{sec:future} we outline the promise of next-generation radial velocity surveys \revision{which will reach $0.1\text{ km s}^{-1}$ velocity precision. Perspective rotation introduces a systematic bias, without meaningfully inflating observation errors. We advocate for star-by-star perspective corrections to become standard data-level practice for all systems within 250 kpc.}

\begin{acknowledgments} 

We thank William Cerny, Nicolas Esser, \revision{Pratik Gandhi,}  Andrew Pace and Nathan Sandford for valuable comments and suggestions. 
This research has made extensive use of the Keck Observatory Archive (KOA), which is operated by the W. M. Keck Observatory and the NASA Exoplanet Science Institute (NExScI), under contract with the National Aeronautics and Space Administration.  

\end{acknowledgments} 

\software{This research made use of many community-developed or community-maintained software packages, including (in alphabetical order):
Astropy \citep{astropy},
IPython \citep{ipython},
Matplotlib \citep{matplotlib},
NumPy \citep{numpy},
Emcee \citep{emcee},
and SciPy \citep{scipy}.
This research has also made use of NASA's Astrophysics Data System.
}

\facility{Keck: DEIMOS}

\bibliographystyle{yahapj}
\bibliography{bib_deimos,software}

\begin{table*}
    \centering
    \caption{PC Gradient Model Parameters}
    \label{tab: fits}
    \begin{tabular}{lccccccc}
        \hline\hline
        Name & $\sigma_{\mathrm{los}}$ & $v_{0}$ & $\nabla v_{x,\mathrm{PC}}$ & $\nabla v_{y,\mathrm{PC}}$ & $\nabla v_{\mathrm{persp}}$ & $\nabla v_{x,\mathrm{meas}} - \nabla v_{x,\mathrm{PC}}$ & $\nabla v_{y,\mathrm{meas}} - \nabla v_{y,\mathrm{PC}}$ \\
             & [$\mathrm{km \;s^{-1}}$] & [$\mathrm{km \;s^{-1}}$] & [$\mathrm{km \;s^{-1}}\; r_{\mathrm{h}}^{-1}$] & [$\mathrm{km \;s^{-1}}\; r_{\mathrm{h}}^{-1}$] & [$\mathrm{km \;s^{-1}}\; r_{\mathrm{h}}^{-1}$] & [$\mathrm{km \;s^{-1}}\; r_{\mathrm{h}}^{-1}$] & [$\mathrm{km \;s^{-1}}\; r_{\mathrm{h}}^{-1}$] \\
        (1)  & (2) & (3) & (4) & (5) & (6) & (7) & (8) \\
        \hline
        \multicolumn{8}{c}{\textbf{Dwarf Galaxies}} \\
        \hline
        Bootes I & $2.57_{-0.39}^{+0.45}$ & $101.46_{-0.45}^{+0.44}$ & $-0.19_{-0.90}^{+0.86}$ & $0.35_{-1.11}^{+1.02}$ & $1.07_{-0.05}^{+0.04}$ & $1.04_{-1.27}^{+1.23}$ & $-0.04_{-1.60}^{+1.50}$  \\
        Coma Berenices & $3.06_{-0.51}^{+0.58}$ & $93.34_{-0.65}^{+0.63}$ & $-0.82_{-1.44}^{+1.45}$ & $-1.49_{-1.43}^{+1.50}$ & $0.61_{-0.04}^{+0.03}$ & $0.62_{-2.03}^{+2.06}$ & $-0.07_{-2.01}^{+2.12}$  \\
        Canes Venatici I & $6.97_{-0.39}^{+0.40}$ & $31.07_{-0.50}^{+0.51}$ & $-0.04_{-1.05}^{+1.11}$ & $0.95_{-1.39}^{+1.41}$ & $0.28_{-0.04}^{+0.06}$ & $0.32_{-1.47}^{+1.54}$ & $0.03_{-1.96}^{+1.95}$  \\
        Draco & $8.85_{-0.22}^{+0.23}$ & $-292.01_{-0.30}^{+0.30}$ & $-0.43_{-0.79}^{+0.78}$ & $-1.42_{-0.54}^{+0.51}$ & $0.21_{-0.01}^{+0.01}$ & $0.23_{-1.12}^{+1.11}$ & $-0.03_{-0.75}^{+0.74}$  \\
        Fornax & $10.77_{-0.31}^{+0.31}$ & $53.43_{-0.43}^{+0.43}$ & $1.32_{-1.85}^{+1.79}$ & $0.65_{-1.66}^{+1.78}$ & $2.08_{-0.05}^{+0.03}$ & $2.13_{-2.64}^{+2.51}$ & $0.17_{-2.38}^{+2.44}$  \\
        Leo I & $8.87_{-0.27}^{+0.27}$ & $285.76_{-0.37}^{+0.38}$ & $-0.57_{-0.46}^{+0.45}$ & $-0.39_{-0.65}^{+0.60}$ & $0.17_{-0.01}^{+0.01}$ & $0.17_{-0.65}^{+0.64}$ & $0.01_{-0.89}^{+0.85}$  \\
        Leo II & $7.47_{-0.37}^{+0.39}$ & $78.90_{-0.51}^{+0.52}$ & $-0.65_{-0.64}^{+0.67}$ & $-0.49_{-0.64}^{+0.63}$ & $0.14_{-0.01}^{+0.01}$ & $0.15_{-0.91}^{+0.94}$ & $-0.0005_{-0.90}^{+0.87}$  \\
        Sculptor & $8.25_{-0.30}^{+0.32}$ & $110.39_{-0.44}^{+0.45}$ & $0.61_{-1.11}^{+1.04}$ & $2.44_{-1.36}^{+1.28}$ & $0.24_{-0.01}^{+0.004}$ & $0.16_{-1.52}^{+1.54}$ & $0.01_{-1.90}^{+1.85}$  \\
        Segue 1 & $2.69_{-0.78}^{+0.93}$ & $203.28_{-0.78}^{+0.79}$ & $-0.23_{-1.34}^{+1.36}$ & $-0.35_{-1.24}^{+1.19}$ & $0.51_{-0.07}^{+0.06}$ & $0.56_{-1.96}^{+1.94}$ & $0.15_{-1.79}^{+1.66}$  \\
        Sextans & $7.90_{-0.41}^{+0.48}$ & $222.33_{-0.59}^{+0.60}$ & $-0.87_{-1.96}^{+1.87}$ & $-2.30_{-2.29}^{+2.17}$ & $1.15_{-0.07}^{+0.06}$ & $1.07_{-2.71}^{+2.65}$ & $0.04_{-3.13}^{+3.16}$  \\
        Ursa Major II & $5.33_{-0.84}^{+0.98}$ & $-118.52_{-1.03}^{+0.98}$ & $0.63_{-2.53}^{+2.22}$ & $-4.44_{-2.75}^{+3.28}$ & $1.79_{-0.13}^{+0.10}$ & $1.73_{-3.63}^{+3.00}$ & $0.01_{-3.75}^{+4.69}$  \\
        Ursa Minor & $7.43_{-0.21}^{+0.24}$ & $-245.93_{-0.29}^{+0.30}$ & $-1.54_{-1.02}^{+0.98}$ & $1.04_{-0.66}^{+0.67}$ & $0.25_{-0.02}^{+0.01}$ & $0.27_{-1.44}^{+1.40}$ & $-0.01_{-0.94}^{+0.93}$  \\
        Willman 1 & $5.57_{-1.04}^{+1.17}$ & $-12.99_{-1.06}^{+1.05}$ & $-4.19_{-2.86}^{+3.55}$ & $-3.49_{-1.24}^{+1.30}$ & $0.17_{-0.03}^{+0.03}$ & $0.24_{-4.14}^{+4.90}$ & $0.01_{-1.74}^{+1.79}$  \\ \\ 
        \hline
        \multicolumn{8}{c}{\textbf{Globular Clusters}} \\
        \hline
        NGC 1904 & $4.93_{-0.48}^{+0.56}$ & $205.83_{-0.74}^{+0.72}$ & $-0.02_{-0.79}^{+0.79}$ & $1.04_{-0.68}^{+0.69}$ & $0.04_{-0.0003}^{+0.0003}$ & $0.03_{-1.10}^{+1.09}$ & $0.02_{-0.97}^{+0.96}$  \\
        NGC 288 & $3.10_{-0.16}^{+0.16}$ & $-42.99_{-0.19}^{+0.20}$ & $2.65_{-0.41}^{+0.42}$ & $0.70_{-0.19}^{+0.19}$ & $0.20_{-0.001}^{+0.001}$ & $0.20_{-0.58}^{+0.60}$ & $-0.01_{-0.27}^{+0.28}$  \\
        NGC 4590 & $3.06_{-0.25}^{+0.29}$ & $-93.45_{-0.35}^{+0.37}$ & $1.28_{-0.52}^{+0.52}$ & $-0.04_{-0.40}^{+0.42}$ & $0.07_{-0.0004}^{+0.0005}$ & $0.05_{-0.74}^{+0.74}$ & $-0.04_{-0.56}^{+0.59}$  \\
        NGC 5053 & $0.79_{-0.29}^{+0.26}$ & $42.46_{-0.18}^{+0.19}$ & $0.39_{-0.42}^{+0.39}$ & $-0.23_{-0.20}^{+0.19}$ & $0.07_{-0.001}^{+0.002}$ & $0.08_{-0.59}^{+0.57}$ & $0.02_{-0.29}^{+0.28}$  \\
        NGC 5897 & $2.44_{-0.21}^{+0.23}$ & $101.30_{-0.26}^{+0.27}$ & $-0.49_{-0.29}^{+0.30}$ & $-0.02_{-0.30}^{+0.30}$ & $0.23_{-0.001}^{+0.001}$ & $0.24_{-0.41}^{+0.42}$ & $0.01_{-0.43}^{+0.43}$  \\
        NGC 6205 & $5.79_{-0.55}^{+0.61}$ & $-244.88_{-1.18}^{+1.15}$ & $-0.89_{-1.01}^{+1.01}$ & $-2.27_{-1.03}^{+1.04}$ & $0.07_{-0.0003}^{+0.0004}$ & $0.06_{-1.43}^{+1.45}$ & $-0.02_{-1.45}^{+1.47}$  \\
        NGC 6341 & $5.28_{-0.51}^{+0.55}$ & $-120.22_{-0.74}^{+0.74}$ & $-1.94_{-0.67}^{+0.67}$ & $-2.39_{-0.69}^{+0.69}$ & $0.05_{-0.0002}^{+0.0003}$ & $0.04_{-0.96}^{+0.97}$ & $-0.02_{-1.00}^{+1.00}$  \\
        NGC 6624 & $3.01_{-0.32}^{+0.37}$ & $56.01_{-0.46}^{+0.46}$ & $0.67_{-0.46}^{+0.47}$ & $0.46_{-0.42}^{+0.45}$ & $0.06_{-0.0002}^{+0.0003}$ & $0.06_{-0.65}^{+0.66}$ & $-0.0002_{-0.59}^{+0.65}$  \\
        NGC 6656 & $6.76_{-0.57}^{+0.68}$ & $-147.15_{-2.05}^{+1.90}$ & $-0.33_{-2.20}^{+2.05}$ & $2.75_{-1.38}^{+1.35}$ & $0.17_{-0.0003}^{+0.0003}$ & $0.13_{-3.04}^{+2.99}$ & $0.01_{-1.92}^{+1.93}$  \\
        NGC 6779 & $4.84_{-0.48}^{+0.58}$ & $-132.56_{-0.72}^{+0.70}$ & $-0.69_{-0.62}^{+0.60}$ & $0.27_{-0.62}^{+0.61}$ & $0.04_{-0.0003}^{+0.0003}$ & $0.03_{-0.84}^{+0.86}$ & $-0.001_{-0.86}^{+0.87}$  \\
        NGC 7078 & $5.90_{-0.64}^{+0.73}$ & $-106.40_{-0.90}^{+0.91}$ & $0.99_{-1.46}^{+1.43}$ & $-0.71_{-0.74}^{+0.77}$ & $0.04_{-0.0002}^{+0.0003}$ & $0.04_{-2.06}^{+2.02}$ & $0.02_{-1.06}^{+1.13}$  \\
        NGC 7089 & $6.15_{-0.43}^{+0.45}$ & $-2.96_{-0.60}^{+0.57}$ & $2.79_{-0.55}^{+0.53}$ & $-0.57_{-0.59}^{+0.59}$ & $0.06_{-0.0004}^{+0.0003}$ & $0.08_{-0.80}^{+0.77}$ & $0.02_{-0.84}^{+0.83}$  \\
        NGC 7099 & $3.55_{-0.28}^{+0.30}$ & $-185.22_{-0.39}^{+0.40}$ & $0.39_{-0.33}^{+0.33}$ & $-1.21_{-0.52}^{+0.51}$ & $0.09_{-0.0002}^{+0.0003}$ & $0.08_{-0.48}^{+0.47}$ & $0.03_{-0.76}^{+0.74}$  \\
        Palomar 13 & $0.78_{-0.41}^{+0.39}$ & $26.00_{-0.26}^{+0.26}$ & $0.36_{-0.35}^{+0.35}$ & $0.12_{-0.31}^{+0.33}$ & $0.07_{-0.002}^{+0.001}$ & $0.06_{-0.51}^{+0.51}$ & $-0.03_{-0.43}^{+0.48}$  \\
        Palomar 5 & $3.11_{-0.74}^{+0.74}$ & $-57.66_{-0.63}^{+0.64}$ & $-0.45_{-1.36}^{+1.28}$ & $-1.67_{-1.35}^{+1.39}$ & $0.37_{-0.002}^{+0.003}$ & $0.30_{-1.89}^{+1.86}$ & $-0.05_{-1.93}^{+1.97}$  \\ \\
        \hline
    \end{tabular}
    \tablecomments{ Kinematic information
        (1): name of system,
        (2): line-of-sight velocity dispersion,
        (3): line-of-sight systemic velocity, 
        (4) \& (5): perspective-corrected velocity gradient components along the $x$- and $y$-axes,
        (6): magnitude of perspective rotation gradient,
        (7) \& (8): residual velocity gradient components along the $x$- and $y$-axes after perspective correction.
    }
\end{table*}

\begin{table*}
    \centering
    \caption{Diagnostic Metrics (Measured \& Perspective Corrected)}
    \label{tab: diagnostic_metrics}
    \begin{tabular}{llcccccc}
        \hline\hline
        Name & $N$ & $\nabla v_{\mathrm{meas}}$ & $\nabla v_{\mathrm{PC}}$ & $\mathrm{SNR}_{\mathrm{meas}}$ & $\mathrm{SNR}_{\mathrm{PC}}$ & $\Delta \log \mathcal{Z}_{\mathrm{meas}}$ & $\Delta \log \mathcal{Z}_{\mathrm{PC}}$ \\
             &     & [$\mathrm{km \;s^{-1}}\; r_{\mathrm{h}}^{-1}$] & [$\mathrm{km \;s^{-1}}\; r_{\mathrm{h}}^{-1}$] & & & & \\
        (1)  & (2) & (3) & (4) & (5) & (6) & (7) & (8) \\
        \hline
        \multicolumn{8}{c}{\textbf{Dwarf Galaxies}} \\
        \hline
        Bootes I & 85 & $0.88 \pm 0.93$ & $0.38 \pm 1.03$ & $0.96$ & $0.38$ & $-3.34 \pm 0.16$ & $-3.72 \pm 0.16$ \\
        Coma Berenices & 78 & $1.55 \pm 1.39$ & $1.68 \pm 1.04$ & $1.43$ & $1.76$ & $-2.46 \pm 0.16$ & $-1.70 \pm 0.16$ \\
        Canes Venatici I & 249 & $1.01 \pm 1.45$ & $0.96 \pm 1.39$ & $0.70$ & $0.73$ & $-3.44 \pm 0.16$ & $-3.35 \pm 0.16$ \\
        Draco & 976 & $1.46 \pm 0.51$ & $1.49 \pm 0.50$ & $2.91$ & $2.99$ & $-0.59 \pm 0.17$ & $-0.33 \pm 0.17$ \\
        Fornax & 669 & $3.50 \pm 1.84$ & $1.48 \pm 1.86$ & $1.90$ & $0.80$ & $-1.18 \pm 0.16$ & $-2.54 \pm 0.16$ \\
        Leo I & 619 & $0.56 \pm 0.61$ & $0.70 \pm 0.59$ & $0.96$ & $1.28$ & $-4.52 \pm 0.17$ & $-4.44 \pm 0.17$ \\
        Leo II & 242 & $0.69 \pm 0.64$ & $0.80 \pm 0.65$ & $1.08$ & $1.23$ & $-4.44 \pm 0.17$ & $-4.32 \pm 0.17$ \\
        Sculptor & 379 & $2.58 \pm 1.28$ & $2.49 \pm 1.28$ & $2.07$ & $1.97$ & $-1.59 \pm 0.16$ & $-1.86 \pm 0.16$ \\
        Segue 1 & 41 & $0.40 \pm 0.98$ & $0.44 \pm 1.58$ & $0.42$ & $0.30$ & $-3.49 \pm 0.15$ & $-3.50 \pm 0.15$ \\
        Sextans & 242 & $2.24 \pm 2.25$ & $2.50 \pm 2.05$ & $1.02$ & $1.27$ & $-1.93 \pm 0.15$ & $-1.83 \pm 0.15$ \\
        Ursa Major II & 65 & $4.61 \pm 3.40$ & $4.18 \pm 3.13$ & $1.45$ & $1.95$ & $-1.50 \pm 0.14$ & $-0.39 \pm 0.14$ \\
        Ursa Minor & 772 & $1.63 \pm 1.09$ & $1.87 \pm 1.12$ & $1.61$ & $1.70$ & $-3.25 \pm 0.17$ & $-2.75 \pm 0.17$ \\
        Willman 1 & 48 & $5.12 \pm 2.33$ & $5.19 \pm 2.36$ & $3.19$ & $3.12$ & $1.95 \pm 0.14$ & $2.07 \pm 0.14$ \\
        \hline
        \multicolumn{8}{c}{\textbf{Globular Clusters}} \\
        \hline
        NGC 1904 & 59 & $1.06 \pm 0.69$ & $1.04 \pm 0.70$ & $1.59$ & $1.55$ & $-3.69 \pm 0.16$ & $-3.05 \pm 0.16$ \\
        NGC 288 & 395 & $2.94 \pm 0.43$ & $2.74 \pm 0.43$ & $6.91$ & $6.52$ & $17.03 \pm 0.18$ & $14.02 \pm 0.18$ \\
        NGC 4590 & 91 & $1.33 \pm 0.53$ & $1.28 \pm 0.52$ & $2.56$ & $2.51$ & $-2.05 \pm 0.17$ & $-2.76 \pm 0.17$ \\
        NGC 5053 & 77 & $0.52 \pm 0.36$ & $0.45 \pm 0.33$ & $1.94$ & $1.88$ & $-3.68 \pm 0.18$ & $-4.76 \pm 0.18$ \\
        NGC 5897 & 139 & $0.26 \pm 0.30$ & $0.49 \pm 0.30$ & $0.91$ & $1.73$ & $-5.89 \pm 0.18$ & $-4.92 \pm 0.18$ \\
        NGC 6205 & 65 & $2.43 \pm 1.22$ & $2.44 \pm 1.22$ & $2.22$ & $2.19$ & $-1.38 \pm 0.16$ & $-1.50 \pm 0.16$ \\
        NGC 6341 & 66 & $3.06 \pm 0.63$ & $3.08 \pm 0.62$ & $4.89$ & $4.99$ & $6.16 \pm 0.16$ & $6.59 \pm 0.16$ \\
        NGC 6624 & 54 & $0.87 \pm 0.46$ & $0.82 \pm 0.46$ & $1.89$ & $1.78$ & $-3.63 \pm 0.17$ & $-3.82 \pm 0.17$ \\
        NGC 6656 & 76 & $2.77 \pm 1.33$ & $2.77 \pm 1.22$ & $2.61$ & $2.63$ & $0.52 \pm 0.15$ & $0.60 \pm 0.15$ \\
        NGC 6779 & 56 & $0.71 \pm 0.60$ & $0.75 \pm 0.61$ & $1.18$ & $1.22$ & $-4.36 \pm 0.16$ & $-4.65 \pm 0.16$ \\
        NGC 7078 & 49 & $1.23 \pm 1.13$ & $1.20 \pm 1.07$ & $1.46$ & $1.47$ & $-3.04 \pm 0.15$ & $-2.44 \pm 0.15$ \\
        NGC 7089 & 119 & $2.91 \pm 0.59$ & $2.85 \pm 0.57$ & $5.03$ & $5.07$ & $7.29 \pm 0.16$ & $6.84 \pm 0.16$ \\
        NGC 7099 & 120 & $1.27 \pm 0.56$ & $1.28 \pm 0.55$ & $2.27$ & $2.33$ & $-3.32 \pm 0.17$ & $-2.95 \pm 0.17$ \\
        Palomar 13 & 59 & $0.43 \pm 0.38$ & $0.38 \pm 0.38$ & $1.12$ & $1.01$ & $-5.37 \pm 0.18$ & $-5.41 \pm 0.18$ \\
        Palomar 5 & 82 & $1.73 \pm 1.50$ & $1.72 \pm 1.65$ & $1.65$ & $1.38$ & $-2.32 \pm 0.15$ & $-2.87 \pm 0.15$ \\
        \hline
    \end{tabular}
    \tablecomments{ Diagnostic metric information
        (1): name of system,
        (2): number of member stars in sample,
        (3) \& (4): measured and perspective-corrected velocity gradient magnitude,
        (5) \& (6): measured and perspective-corrected velocity gradient  signal-to-noise ratio,
        (7) \& (8): logarithmic Bayesian evidence difference for measured and perspective-corrected kinematic fits ($\log \mathcal{Z}_G/\mathcal{Z}_{NG}$).
    }
\end{table*}
\clearpage
\appendix
\section{Analytical Derivations of Kinematic Biases}
\label{sec:app_derivations}

In this appendix, we provide the full mathematical derivations for the velocity dispersion inflation (\S\,\ref{sec:app_vdisp}) and the least-squares covariance formulation (\S\,\ref{sec:app_grad_cov}) presented in \S\,\ref{sec: analytical_pred}.

\subsection{Derivation of Velocity Dispersion Inflation}
\label{sec:app_vdisp}
Starting from the line-of-sight velocity model defined in Eq.~\eqref{eq: pgrad_model} with $\boldsymbol{\nabla v} = \boldsymbol{\nabla v_{\rm pers}}$
\begin{equation}
v_{{\rm meas},i} = v_0 + \sigma_{\rm int} + v_{{\rm err},i} + \boldsymbol{\nabla v_{\rm pers}} \cdot \boldsymbol{x_i}
\end{equation}
The observed sample velocity variance across $N$ stars is
\begin{equation}
\sigma^2_{\rm obs} = \frac{1}{N}\sum_{i=1}^N (v_{{\rm meas},i} - \langle v_{\rm meas} \rangle)^2
\end{equation}
Assuming that the intrinsic dispersion ($\sigma_{\rm int}$), observational errors ($v_{{\rm err},i}$), and spatial coordinates ($\boldsymbol{x_i}$) are mutually uncorrelated, the cross-terms vanish in expectation value. The expression reduces to the sum of independent variance components:
\begin{equation}
\sigma^2_{\rm obs} = \frac{1}{N} \left( \sum_{i=1}^N \sigma^2_{\rm int} + v_{{\rm err},i}^2 + (\boldsymbol{\nabla v_{\rm pers}} \cdot \boldsymbol{x_i})^2 \right)
\end{equation}
Because individual observational velocity errors are empirically characterized, their mean contribution $\langle v_{\rm err}^2 \rangle$ is subtracted from the observed variance to isolate the measured dispersion
\begin{equation}
\sigma_{\rm meas} = \sqrt{\sigma^2_{\rm obs} - \langle v_{\rm err}^2 \rangle} = \sqrt{\sigma_{\rm int}^2 + L^2 \nabla v_{\rm pers}^2}
\end{equation}
where $L^2 = \langle x_{\parallel}^2 \rangle$ is the mean-squared stellar distance projected along the gradient axis. Factoring out $\sigma_{\rm int}$ directly yields the dispersion inflation factor given in Eq.~\eqref{eq: disp_factor}.

\subsection{Linear Least-Squares Matrix Covariance Formulation}
\label{sec:app_grad_cov}

To fit for a 2D velocity gradient model ($v_{{\rm meas},i} = v_0 + \sigma_{\rm int} + v_{{\rm err},i} + \boldsymbol{\nabla v_{{\rm meas}}} \cdot \boldsymbol{x}_i$), we follow the linear algebra framework of \citet{hoggDataAnalysisRecipes2010}. For a sample of $N$ stars, we construct the data vector $Y$, design matrix $A$, and covariance matrix $C$
\begin{equation}
Y = \begin{bmatrix} v_{{\rm meas},1} \\ \vdots \\ v_{{\rm meas},N} \end{bmatrix}, \quad
A = \begin{bmatrix} 1 & x_1 & y_1 \\ \vdots & \vdots & \vdots \\ 1 & x_N & y_N \end{bmatrix}, \quad
C = \begin{bmatrix} \sigma_{1}^2 & 0 & \dots & 0 \\ \vdots & \ddots & \dots & 0 \\ 0 & 0 & \dots & \sigma_{N}^2 \end{bmatrix}
\end{equation}
The analytical least-squares best-fit parameter vector $\boldsymbol{X} = [v_0, \nabla v_{{\rm meas},x}, \nabla v_{{\rm meas},y}]^T$ and its associated parameter covariance matrix are given by
\begin{equation}
\boldsymbol{X} = [A^T C^{-1} A]^{-1} [A^T C^{-1} Y], \qquad \mathrm{Cov}(\boldsymbol{X}) = [A^T C^{-1} A]^{-1}
\end{equation}
Assuming uniform velocity errors such that $\sigma_i^2 = \sigma^2 = \sigma_{\rm int}^2 + \langle v_{\rm err}^2 \rangle$, the noise matrix simplifies to $C = \sigma^2 I$. Evaluating $[A^T A]^{-1}$ yields the component variances
\begin{equation}
\sigma^2_{\nabla v_{{\rm meas},x}} = \sigma^2 \frac{\sum y_i^2}{\sum x_i^2 \sum y_i^2 - (\sum x_i y_i)^2}, \qquad
\sigma^2_{\nabla v_{{\rm meas},y}} = \sigma^2 \frac{\sum x_i^2}{\sum x_i^2 \sum y_i^2 - (\sum x_i y_i)^2}
\end{equation}
For a spatial distribution that is symmetric and well-sampled ($\sum x_i^2 = N L_x^2$, $\sum y_i^2 = N L_y^2$, and cross-terms $\sum x_i y_i = 0$), these simplify to
\begin{equation}
\sigma_{\nabla v_{{\rm meas},(x,y)}} = \frac{\sigma}{L_{x,y}\sqrt{N}}
\end{equation}
Dividing the overall measured gradient magnitude $\nabla v_{\rm meas}$ by this uncertainty component produces the SNR presented in Eq.~\eqref{eq: SNR}.

\end{document}